\documentclass[%
prb,
reprint,
single-spaced,
superscriptaddress,
 amsmath,amssymb,
 aps,
floatfix,
longbibliography,
]{revtex4-2}
\usepackage{cprotect}
\usepackage{bm}
\usepackage{graphicx,xcolor}
\usepackage{textcomp} 
\usepackage{dcolumn}
\usepackage{bm}
\usepackage{physics}

\usepackage{color}
\usepackage[version=4]{mhchem}
\usepackage{booktabs}
\usepackage[percent]{overpic}
\usepackage{dcolumn}
\usepackage{bm}
\usepackage{tabularx}

\begin{document}

\preprint{APS/123-QED}

\title{Electron–phonon scattering and thermal transport in hcp Mg and the Mg–Zn–Y W phase} 

\author{Nonoka Mikita}
\affiliation{
Department of Materials Science,
Graduate School of Science and Technology, Kumamoto University, Kumamoto, 860-8555, Japan
}%
\author{Takao Tsumuraya}\email[Corresponding author: ]{tsumu@kumamoto-u.ac.jp}
\affiliation{
Department of Materials Science,
Graduate School of Science and Technology, Kumamoto University, Kumamoto, 860-8555, Japan
}%
\affiliation{%
Magnesium Research Center, Light Metals Research Hub, Kumamoto University, Kumamoto 860-8555, Japan
}%
\date{\today}
\begin{abstract}
Understanding thermal transport in individual intermetallic
phases helps clarify heat conduction in multiphase Mg alloys.
We investigate electronic and lattice thermal transport
in hexagonal close-packed (hcp) Mg and the Heusler-type
W phase in Mg--Zn--Y alloys using first-principles calculations and Boltzmann
transport theory.
Electronic relaxation times are determined from
electron--phonon scattering using density-functional
perturbation theory and Wannier interpolation.
Despite its lower electronic density of states (DOS) near the Fermi level due to a pseudogap, the W phase shows higher
electron--phonon scattering rates near the Fermi level
than hcp Mg, which is consistent with stronger coupling to
low-frequency phonons.
Electronic heat conduction dominates in both phases.
A thermal-transport-weighted decomposition shows that the
lower electronic thermal conductivity of the W phase relative
to hcp Mg is mainly due to its smaller weighted mean-square
electron group-velocity component. Its lower DOS and shorter
relaxation time also contribute.
\end{abstract}

\maketitle
\section{Introduction}
In metals, heat is conducted by electrons and
phonons, but the electronic contribution usually dominates.
The electronic thermal conductivity depends on the density
of states (DOS), the velocities of the heat-carrying
electronic states, and their relaxation times. 
Therefore, the conductivity difference between
a metal and an intermetallic compound cannot be inferred
from the DOS alone.
Density-functional perturbation theory
(DFPT)~\cite{baroni2001}, combined with Wannier
interpolation~\cite{Giustino2007,Ponce2016EPW,Lee2023EPW},
provides a first-principles method for evaluating
electron--phonon scattering rates.

Mg alloys are attractive candidates for lightweight
components that require both mechanical strength and efficient
heat dissipation. 
Pure Mg has a relatively high thermal conductivity of approximately
156~W\,m$^{-1}$\,K$^{-1}$ at 300~K~\cite{touloukian1970,ho1972thermal}; alloying generally reduces it through additional carrier scattering.
Measurements performed on binary Mg alloys have shown that increasing the alloying-element content raises electrical resistivity and reduces
thermal conductivity~\cite{ying2014binary}. 
Therefore, developing Mg alloys
for thermal management requires fine control over solute
concentrations and the strengthening microstructure~\cite{rudajevova2003,su2018solute,kawamura2022mgalca}.

The Mg--Zn--Y system has attracted considerable attention because it can form high-strength alloys containing long-period stacking-ordered
(LPSO) structures~\cite{kawamura2001rapidly, abe2002long}.
In Mg--Zn--Y and Mg--Zn--Gd alloys, Yamasaki and Kawamura found that precipitation of the
LPSO phase reduces the solute concentration in the $\alpha$-Mg matrix and increases the thermal
conductivity~\cite{yamasaki2009}.
More recently, Wang \textit{et al.}~\cite{wang2024mgzny} reported that heat treatment increased
the thermal conductivity of a Mg--1.88Zn--0.75Y (at.\%) cast alloy from 114 to 141~W\,m$^{-1}$\,K$^{-1}$.
The alloy contained $\alpha$-Mg, the Heusler-type W phase (Mg$_3$Zn$_3$Y$_2$)~\cite{padezhnova1982}, and icosahedral (I) phases~\cite{tsai2000zmy,takakura1998hex}.
The improvement was attributed to fine W-phase precipitation
and the accompanying reduction in the concentration of
solute Y in the $\alpha$-Mg matrix~\cite{wang2024mgzny}.

The increase in thermal conductivity upon precipitation
is commonly attributed to the purification of the
$\alpha$-Mg matrix, that is, the removal of solute atoms~\cite{rudajevova2003,yamasaki2009,wang2024mgzny}.
This
interpretation, however, is inferred primarily from bulk measurements
combined with microstructural observations. The secondary phases
themselves also conduct heat, and the precipitate--matrix interfaces
may further affect heat transport~\cite{wang2015mgsn,shang2025}.
However, 
separating their individual contributions to  the measured bulk value requires knowledge of the thermal conductivity of the
constituent phases, which is rarely available; for example, Wang \textit{et al.}~\cite{wang2015mgsn} evaluated the thermal conductivity of the $\alpha$-Mg
matrix in an aged Mg--5Sn alloy using the Maxwell model,
with the Mg$_2$Sn precipitate conductivity fixed at
6.04~W\,m$^{-1}$\,K$^{-1}$ based on published data.
This analysis illustrates the need for the thermal
conductivity of the precipitate phase as an independent
input.

First-principles calculations provide a complementary
approach to evaluating the intrinsic thermal conductivity
of individual phases.
For metallic compounds, evaluating the electronic
contribution requires both the electronic band structure
and carrier relaxation times.
Although previous studies have addressed elemental metals~\cite{Tong2019}
and Mg--Zn compounds~\cite{Wang2023},
the electronic and lattice contributions to thermal
transport in the Mg--Zn--Y W phase remain unresolved.

The W phase has a pseudogap near the Fermi
level~\cite{ma2015wphase,ishii2002approximants}.
Previous studies have considered the relationship between a minimum in the DOS
and electronic stabilization for hcp
metals~\cite{JYamashita_BeMg73} and LPSO
structures of Mg--Zn--Y alloys~\cite{tsumuraya2022lpso}.
For thermal transport, the lower DOS may suppress
electron--phonon scattering by reducing the number of
available final electronic states, potentially increasing
the relaxation time.
A first-principles study of 40 metallic materials found
a negative correlation between the electronic DOS
near the Fermi level and electronic thermal
conductivity~\cite{xia2025critical}.
For the W phase, however, how its reduced DOS and
phonon coupling together determine the relaxation time
remains unresolved.

Here, we study how electronic structure and
electron--phonon scattering determine the thermal
conductivity of hcp Mg and the W phase.
We evaluate the electronic and lattice contributions
using first-principles calculations and Boltzmann
transport theory, with electronic relaxation times
determined explicitly from electron--phonon scattering.
In addition, we decompose the electronic thermal-conductivity ratio
into contributions from the thermally weighted DOS, the
mean squared carrier velocity, and the relaxation time.
We further examine how coupling to low-frequency phonons
affects electron scattering in the presence of a pseudogap.

\section{Computational Methods}
\subsection{Crystal structure}
\label{sec:structural_models}
\begin{figure}[!t]
    \centering
    \includegraphics[width=0.98\linewidth,keepaspectratio]
    {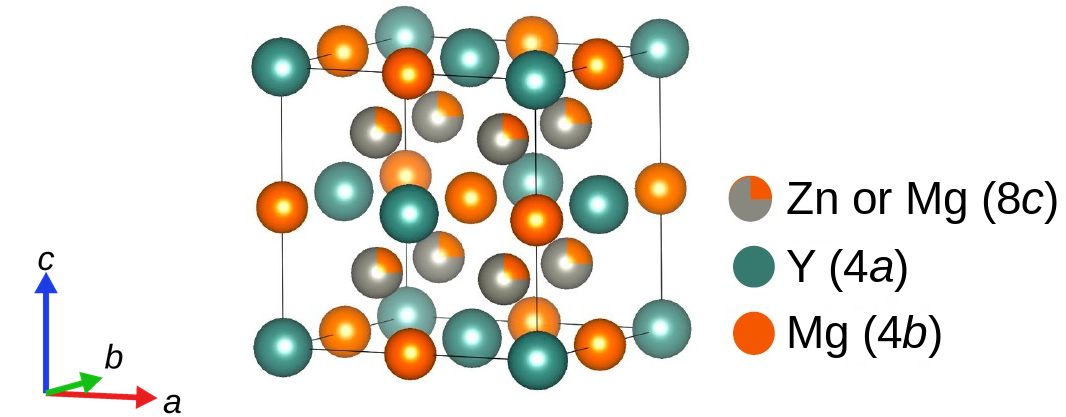}
    \caption{Crystal structure of the W phase. Y and Mg occupy the
    4$a$ and 4$b$ Wyckoff positions, respectively, while Zn and Mg
    share the 8$c$ position~\cite{SAHLBERG2007}.}
    \label{fig:structure_w}
\end{figure}

Pure Mg adopts the hcp structure with space group
$P6_3/mmc$.
As illustrated in Fig.~\ref{fig:structure_w},
the W phase adopts a cubic Heusler-type $L2_1$ structure
with space group $Fm\bar{3}m$ and lattice parameter
$a=6.91$~\AA~\cite{SAHLBERG2007}.
Its composition is expressed as
Mg$_{12-8x}$Zn$_{8x}$Y$_4$, where $x$ is the Zn
occupancy fraction at the $8\mathrm{c}$ sites
($x=0$--$1$).
Y and Mg occupy the 4$a$ and 4$b$ Wyckoff positions, respectively, whereas Zn and Mg share the 8$c$ sites with reported occupancies of 76.5\% and 23.5\%, respectively~\cite{SAHLBERG2007}.
\begin{figure}[!t]
    \centering
    \includegraphics[width=0.85\linewidth,keepaspectratio]{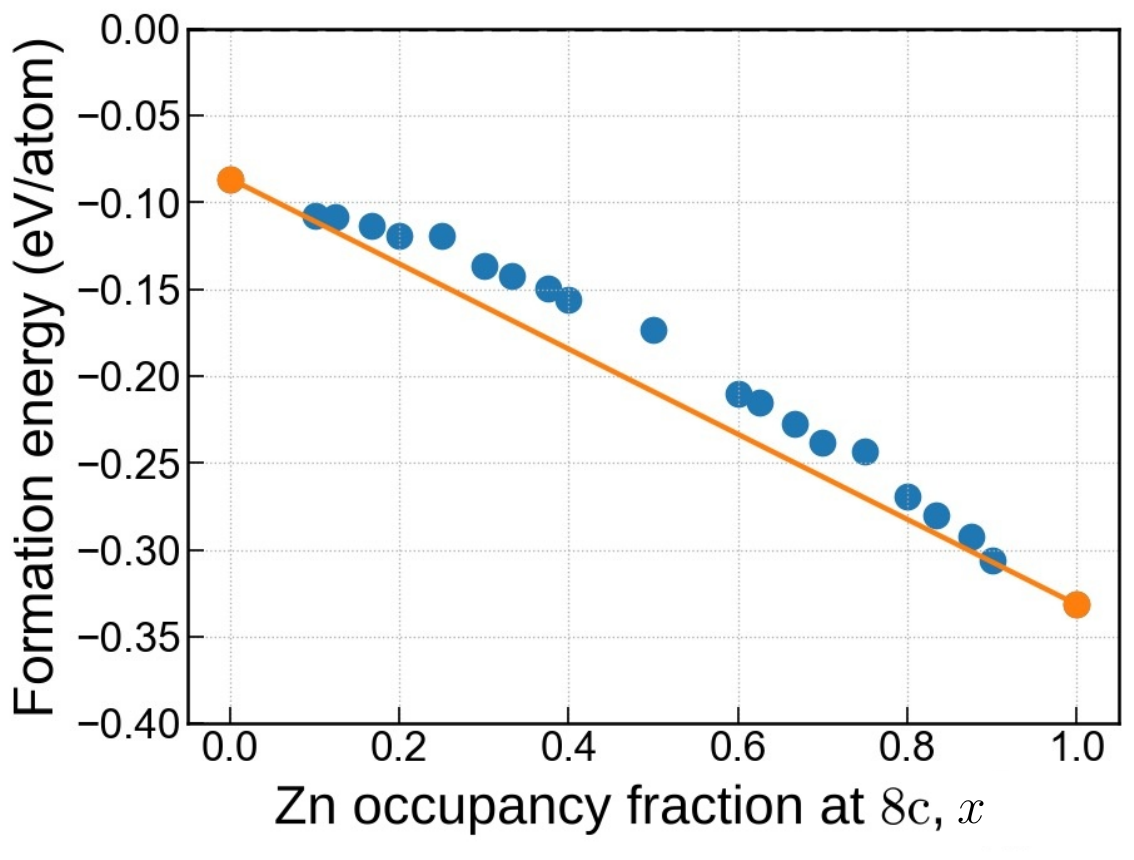}
\caption{Formation energies per atom of \ce{Mg_{3-2x}Zn_{2x}Y}
($x = 0$--$1$) as a function of the \ce{Zn} occupancy fraction $x$ at the 8$c$ sites.
The blue circles represent the calculated \ce{Mg}/\ce{Zn} configurations,
and the orange line connects the two end members.
The endpoint $x = 1$ corresponds to \ce{MgZn2Y} with complete substitution
of 8$c$ sites by \ce{Zn}, which is used in the thermal-transport calculations.}
\label{fig:formation_energy}
\end{figure}

We enumerate the structures for the Mg/Zn configurations on the 8$c$
Wyckoff position in supercells containing up to four primitive cells using
the Hart--Forcade algorithm~\cite{Hart08,Hart09} as implemented in \textsc{icet}~\cite{2019icet,icet2024}.
The occupations of the 4$a$ and 4$b$ sites are fixed to Y and Mg,
respectively. We calculate the formation energy of each enumerated configuration using first-principles density-functional theory (DFT) calculations.

The formation energy per atom is
defined as
\begin{equation}
\Delta E_{\mathrm{f}}
=
\frac{
E_{\mathrm{tot}}
-N_{\mathrm{Mg}}\mu_{\mathrm{Mg}}
-N_{\mathrm{Zn}}\mu_{\mathrm{Zn}}
-N_{\mathrm{Y}}\mu_{\mathrm{Y}}
}{
N_{\mathrm{Mg}}+N_{\mathrm{Zn}}+N_{\mathrm{Y}}
},
\end{equation}
where $E_{\mathrm{tot}}$ is the total energy of each configuration,
$N_i$ is the number of atoms of element $i$, and
$\mu_{\mathrm{Mg}}$, $\mu_{\mathrm{Zn}}$, and $\mu_{\mathrm{Y}}$
are the equilibrium energies per atom of elemental hcp Mg, hcp Zn, and hcp Y,
respectively.

The formation energies of the enumerated configurations are
calculated within the generalized gradient approximation
using the Perdew--Burke--Ernzerhof (PBE) functional revised for solids
(PBEsol)~\cite{pbesol08}. 
Calculations are also performed using
the original PBE functional to assess the sensitivity of the
results to the exchange--correlation functional~\cite{GGA_PBE}.
To compare the stability of ordered and disordered Mg/Zn
occupations on the 8$c$ sublattice, we fit a cluster
expansion model~\cite{connolly1983,sanchez1984,terakura1987} to the DFT
energies of the enumerated configurations using Bayesian automatic relevance determination regression~\cite{tipping2001sparse}. The configurational free energy of the disordered state is shown in Supplemental Material~\cite{WphaseSuppl}.

\subsection{Lattice thermal conductivity}
The second- and third-order interatomic force constants are obtained using the finite-displacement method in supercells~\cite{ParlinskiKawazoe}, as implemented in \textsc{phono3py}~\cite{phono3py,Togo2023,TogoReview2023}. 
A 5$\times$5$\times$3 supercell of the primitive cell is used for hcp Mg, whereas a 2$\times$2$\times$2 supercell of the conventional cell is used for the W phase. 
For both systems, the atomic forces
in the displaced supercells are calculated using a
$4\times4\times4$ $k$-point mesh. 
The self-consistent-field calculations are performed using
\textsc{Quantum ESPRESSO 6.8} with the PBEsol~\cite{pbesol08} and
Garrity--Bennett--Rabe--Vanderbilt ultrasoft
pseudopotentials~\cite{GBRV2014}.
The lattice thermal conductivities are evaluated using
$31\times31\times19$ and $15\times15\times15$ $q$-point meshes for hcp Mg and the W phase, respectively.

\begin{table}[htbp]
  \renewcommand{\arraystretch}{1.4}
  \setlength{\tabcolsep}{12pt}
  \caption{Structural parameters of the W phase reported
  experimentally~\cite{SAHLBERG2007}. 
  The space group is
  $Fm\bar{3}m$ (no.~225) and the lattice parameter is
  $a = 6.91$~\AA. 
  In the MgZn$_2$Y structure used for the thermal-transport calculations, the $8\mathrm{c}$ sites are fully occupied by Zn.
  }
\label{tab:structure_params_conventional}
  \begin{tabular}{cccc}
    \toprule
    Atom & Site & $(x,y,z)$ & Occupancy \\
    \midrule
    Y     & 4$a$ & (0, 0, 0)       & 1 \\
    Mg    & 4$b$ &$(\tfrac12,\tfrac12,\tfrac12)$ & 1 \\
    Zn/Mg & 8$c$ & $(\tfrac14,\tfrac14,\tfrac14)$ & $0.765/0.235$ \\
    \bottomrule
  \end{tabular}
\end{table}

\subsection{Electronic thermal conductivity and electron–phonon scattering}
The electronic structures and electron–phonon interactions are calculated using \textsc{Quantum ESPRESSO 7.5}~\cite{QE2009,QE2017}.
We used \textsc{EPW} (electron--phonon Wannier)~\cite{Giustino2007,Ponce2016EPW,Lee2023EPW} 
to interpolate the electron--phonon matrix elements onto fine
grids and calculate the electron relaxation times.
We used the PBE exchange--correlation functional and norm-conserving
pseudopotentials from the \textsc{PseudoDojo}
library~\cite{vanSetten2018}, which is generated using the optimized
norm-conserving Vanderbilt scheme~\cite{Hamann2013}. The choice
of norm-conserving pseudopotentials follows the EPW implementation
described by Lee \textit{et al.}~\cite{Lee2023EPW}
The wave-function and charge-density cutoffs are set to 100 and 400 Ry, respectively. The crystal structures are optimized until the total-energy change and the maximum residual force are below 4.0$\times$10$^{-5}$ Ry and 1.0$\times$10$^{-4}$ Ry/bohr, respectively.

For hcp Mg, the electronic states are calculated on a $12 \times 12 \times 8$ $k$-point mesh, whereas the phonons and electron–phonon matrix elements are calculated on a $6 \times 6 \times 4$ $q$-point mesh. 
Eight maximally localized Wannier functions (MLWFs), initialized
with Mg $s$ and $p$ orbitals, are constructed using
\textsc{Wannier90}~\cite{Marzari1997,Souza2001,pizzi2020wannier90}.
The electronic bands and electron--phonon matrix elements are
then interpolated onto fine $60\times60\times40$ $k$-point and
$40\times40\times28$ $q$-point meshes~\cite{Giustino2007}.
The accuracy of the Wannier interpolation used in the electronic transport and electron--phonon calculations is demonstrated in the Supplemental Material~\cite{WphaseSuppl}.

For the W phase, the electronic states are calculated on a coarse $12 \times 12 \times 12$ $k$-point mesh, whereas the phonons and electron–phonon matrix elements are calculated using DFPT on a coarse $6 \times 6 \times 6$ $q$-point mesh. Twenty-four MLWFs are constructed using the
selected-columns-of-the-density-matrix method for
initialization~\cite{Damle2018}.
The electronic bands and electron--phonon matrix elements are
then interpolated onto fine $60\times60\times60$ $k$-point and
$16\times16\times16$ $q$-point meshes.
The interpolated matrix elements are used to evaluate the electron–phonon scattering rates. The self-consistent linear-response threshold for the DFPT calculations is set to $1.0 \times 10^{-14}$.

The electronic transport coefficients are expressed in terms of the
transport distribution function (TDF) as
\begin{equation}
K_{\alpha\beta}^{(p)}
=
\int d\varepsilon\,
(\varepsilon-\mu)^p
\left(-\frac{\partial f}{\partial\varepsilon}\right)
\Sigma_{\alpha\beta}(\varepsilon),
\end{equation}
where $\mu$ is the chemical potential and $f$ is the Fermi--Dirac
distribution function. The TDF is
defined as
\begin{equation}
\Sigma_{\alpha\beta}(\varepsilon)
=
\frac{1}{V N_{\mathbf{k}}}
\sum_{n\mathbf{k}}
v_{n\mathbf{k},\alpha}
v_{n\mathbf{k},\beta}
\tau_{n\mathbf{k}}
\delta(\varepsilon-\varepsilon_{n\mathbf{k}}),
\label{eq:tdf}
\end{equation}
where $V$ is the unit-cell volume, 
$N_{\mathbf{k}}$ is the number of sampled $\mathbf{k}$ points, $v_{n\mathbf{k},\alpha}$ is the band velocity, and
$\tau_{n\mathbf{k}}$ is the relaxation time.

Within the constant relaxation time
approximation (CRTA), $\tau_{n\mathbf{k}}$ in the TDF is replaced by $\langle\tau_e\rangle$.
The electronic transport
coefficients are then evaluated using BoltzWann on dense
$100\times100\times66$ and $100\times100\times100$ $k$-point meshes
for hcp Mg and the W phase, respectively~\cite{Pizzi2014}.

The electronic thermal-conductivity tensor under the condition of
zero electric current is given by
\begin{equation}
\boldsymbol{\kappa}_{\mathrm e}
=
\frac{1}{T}
\left[
\mathbf{K}^{(2)}
-
\mathbf{K}^{(1)}
\left(\mathbf{K}^{(0)}\right)^{-1}
\mathbf{K}^{(1)}
\right].
\label{eq:kappae}
\end{equation}
The first term, $K^{(2)}/T \equiv \kappa_e^{(0)}$, is the electronic
thermal conductivity at zero electric field. The second term corrects
for the thermoelectric coupling so that no net electric current
flows. 
Equation~\eqref{eq:kappae} can equivalently be written as
\begin{equation}
  \kappa_e = \kappa_e^{(0)} - T\,S\,\sigma\,S,
\end{equation}
where $\sigma$ and $S$ are the electrical conductivity and Seebeck
coefficient tensors, respectively. 
For both crystals, the transport tensors are diagonal
in the chosen Cartesian coordinate system.
Equation~\eqref{eq:kappae} therefore reduces to
\begin{equation}
  \kappa_e^{\alpha\alpha}
    = \kappa_e^{(0),\alpha\alpha}
    - T\,\sigma^{\alpha\alpha}\left(S^{\alpha\alpha}\right)^{2}.
    \label{eq:correction}
\end{equation}

For both hcp Mg and the W phase, the magnitude of the second term at
300~K is no more than approximately 0.1\% of $\kappa_e^{(0)}$.
We therefore use the approximation
\begin{equation}
  \kappa_e \simeq \kappa_e^{(0)} = \frac{K^{(2)}}{T}.
  \label{eq:kappa2T}
\end{equation}

The state-dependent electron--phonon scattering rates,
$\tau_{n\mathbf{k}}^{-1}$, are calculated from the interpolated
electron--phonon matrix elements using EPW~\cite{
Noffsinger2010EPW,Ponce2016EPW,Lee2023EPW}.
An effective relaxation time, $\langle\tau_e\rangle$, is then obtained
as an energy-weighted average of $\tau_{n\mathbf{k}}$ following
Ref.~\cite{Wang2023}:
\begin{equation}
\langle\tau_e\rangle
=
\frac{
\displaystyle
\sum_{n\mathbf{k}}
(\varepsilon_{n\mathbf{k}}-\mu)^2
\left(
-\frac{\partial f}{\partial\varepsilon}
\right)_{\varepsilon=\varepsilon_{n\mathbf{k}}}
\tau_{n\mathbf{k}}
}{
\displaystyle
\sum_{n\mathbf{k}}
(\varepsilon_{n\mathbf{k}}-\mu)^2
\left(
-\frac{\partial f}{\partial\varepsilon}
\right)_{\varepsilon=\varepsilon_{n\mathbf{k}}}
},
\label{eq:tauavg}
\end{equation}
The energy-dependent weighting
factor in Eq.~(\ref{eq:tauavg}) is the same as that appearing in
the second-order transport moment, $K^{(2)}$. The velocity factors
enter separately through the TDF.

\section{Results and Discussion}
\subsection{Crystal structure of the W phase}
To select a structural model for the thermal-transport
calculations, we first examined the relative stability of
Mg/Zn configurations on the $8c$ sites.
Among the configurations examined, the MgZn$_2$Y end member,
in which Zn fully occupies the 8$c$ sites, has the lowest
formation energy.
All intermediate Mg/Zn configurations lie above the line
connecting the two end members, as shown in
Fig.~\ref{fig:formation_energy}.
We therefore selected MgZn$_2$Y as the W-phase model for
the thermal-transport calculations.
This composition is also consistent with the stoichiometric
composition of the Heusler-type W phase reported
experimentally~\cite{Hamaya2013}.
The Zn occupancy of the $8c$ sites is 1 in this model,
compared with 0.765 in the experimentally reported
structure~\cite{SAHLBERG2007}.
The experimental structural parameters and site occupancies
are summarized in Table~\ref{tab:structure_params_conventional}.

Phase-separation tendencies in Mg--Zn--Y hcp alloys
have been predicted using first-principles-based
thermodynamic approaches~\cite{Iikubo2013,Yuge2016}.
For the W phase, we use the cluster expansion described
in Sec.~\ref{sec:structural_models} to evaluate the
configurational mixing free energy of the homogeneous
disordered phase within the Bragg--Williams approximation.
At 300~K, the free energy has negative curvature over
a range of intermediate Zn occupancies on the $8c$ sites
for both PBEsol and PBE, indicating a chemical spinodal
instability~\cite{cahn1961spinodal}.
Configurational entropy lowers the mixing free energy below
zero at some compositions at elevated temperatures.
However, even at 1300~K, phase separation can further lower
the free energy over a range of intermediate compositions
for both functionals.
The free-energy curves and spinodal boundaries are shown
in Fig.~S2 of the Supplemental Material~\cite{WphaseSuppl}.

\subsection{Phonon properties and lattice thermal conductivity}
\begin{figure*}[!t]
    \centering
    \includegraphics[width=\textwidth]{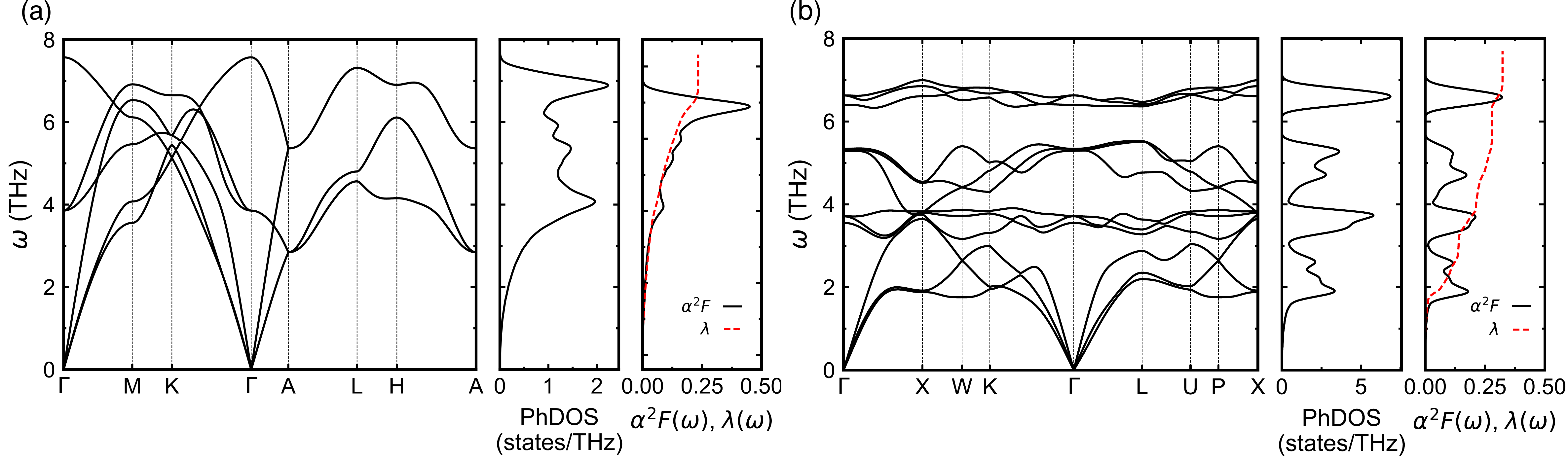}
    \caption{Phonon dispersions, phonon density of states (PhDOS),
    Eliashberg spectral functions $\alpha^2F(\omega)$, and cumulative
    electron--phonon coupling parameters $\lambda(\omega)$ of
    (a) hcp Mg and (b) the W phase. The dashed red curves represent the cumulative
electron--phonon coupling parameters $\lambda(\omega)$.}
    \label{fig:phonobands}
\end{figure*}

As shown in Fig.~\ref{fig:phonobands}, the phonon dispersions
of both hcp Mg and the W phase contain no imaginary-frequency
modes, confirming their dynamical stability.
The W phase has nine optical branches, compared with
three in hcp Mg, reflecting their primitive cells
containing four and two atoms, respectively.
Several optical branches of the W phase are relatively flat.

\begin{figure}[!tb]
    \centering
    \includegraphics[width=0.95\linewidth]{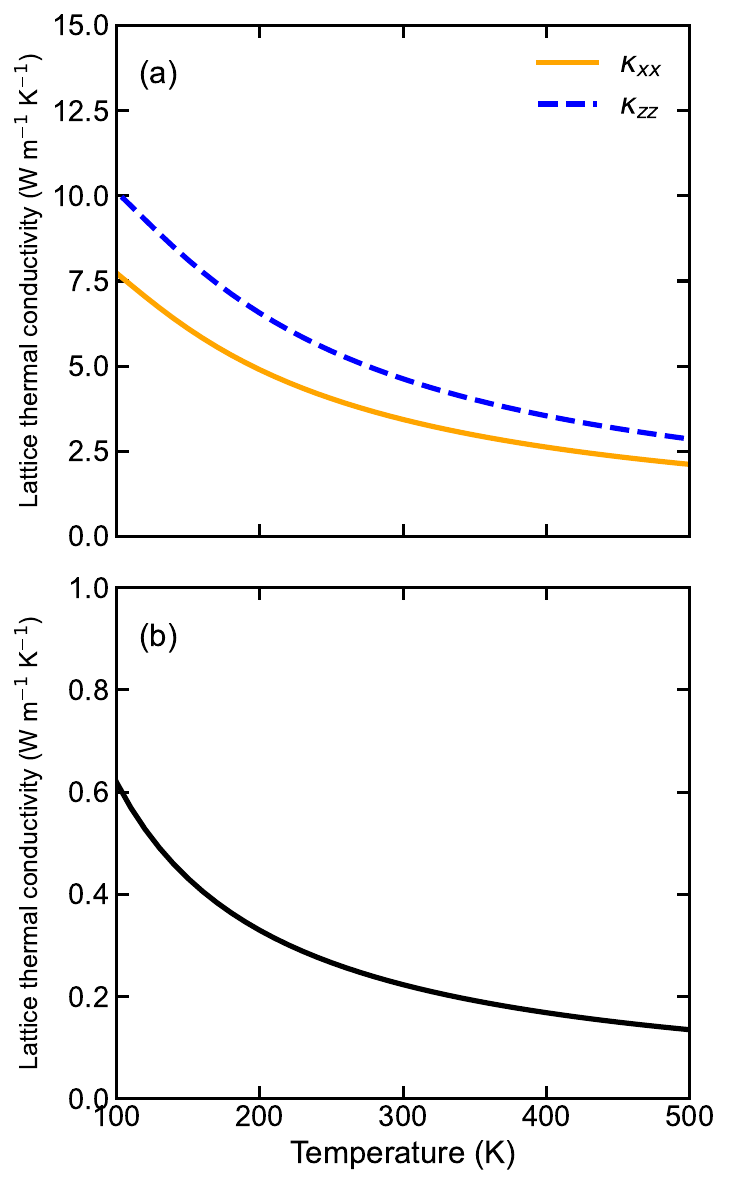}
    \caption{Calculated temperature dependence of the lattice thermal
    conductivity of (a) hcp Mg and (b) the W phase. The in-plane and cross-plane components
    are shown for hcp Mg, whereas the cubic W phase is isotropic.
    Note the different vertical scales in the two panels.}
\label{fig:phonoconduc}
\end{figure}

\begin{figure}[!tb]
    \centering
    \includegraphics[width=0.95\columnwidth]{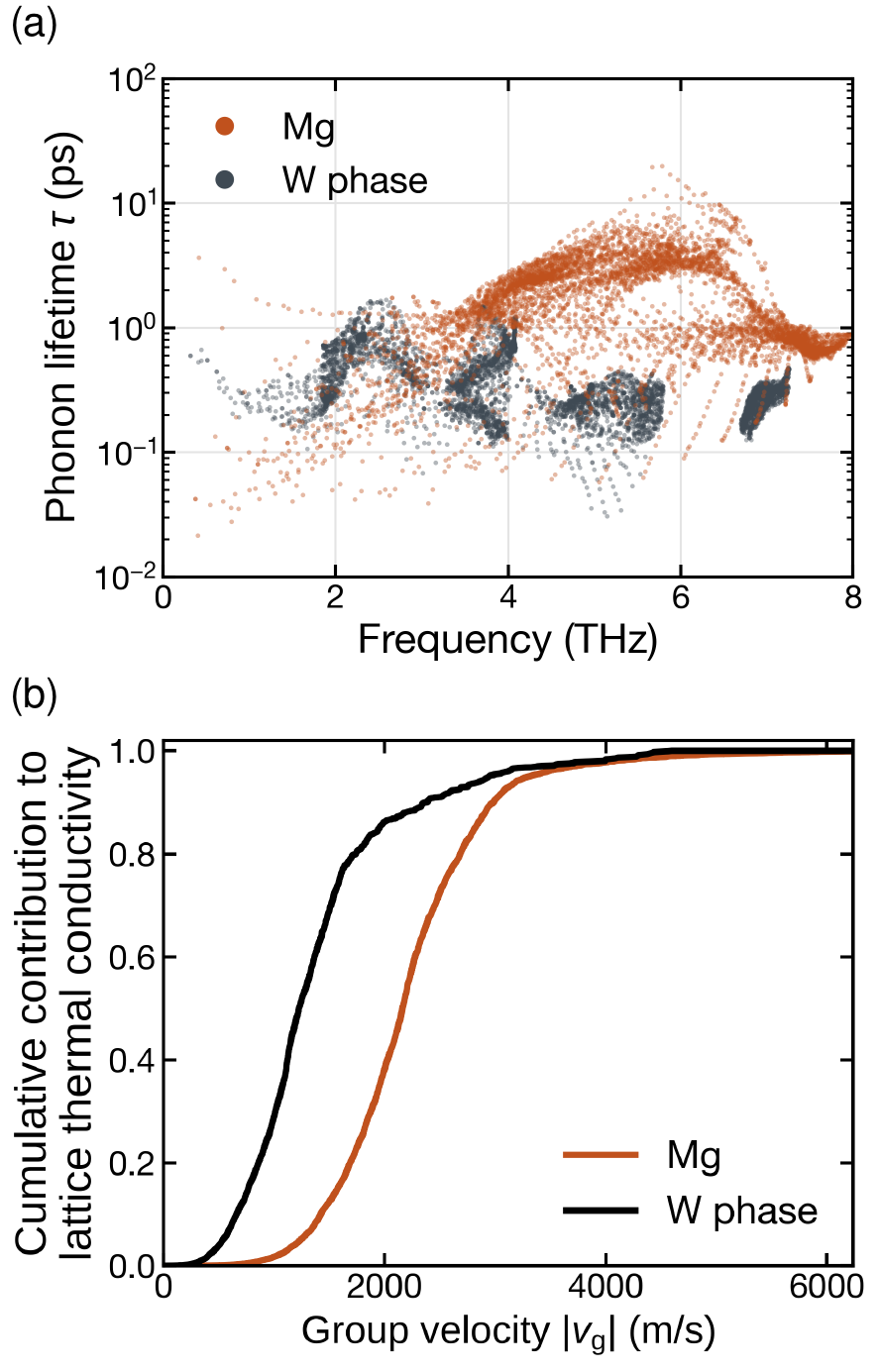}
    \caption{Phonon transport properties of hcp Mg and the W phase at
    300~K. (a) Mode-resolved phonon lifetimes as functions of phonon
    frequency. 
    (b) Normalized cumulative contribution to $\kappa_p^{xx}$
as a function of the phonon group-velocity magnitude $|\mathbf{v}_g|$.
    }
    \label{fig:phonon_transport}
\end{figure}

The lattice thermal conductivity of the W phase is substantially
lower than that of hcp Mg over the temperature range examined.
Figure~\ref{fig:phonoconduc} shows the temperature dependence,
and Table~\ref{tab:lattice_transport} summarizes the values
at 300~K.
At this temperature, hcp Mg has thermal conductivities of
3.43 and 4.62 W\,m$^{-1}$\,K$^{-1}$ within the basal plane
and along the $c$-axis, respectively, whereas the cubic
W phase has an isotropic value of
0.22~W\,m$^{-1}$\,K$^{-1}$.

\begin{table}[htbp]
\centering
\caption{Calculated lattice thermal conductivities of hcp Mg and the W phase at 300 K. Supercell sizes used in the force-constant calculations are also listed.}
\label{tab:lattice_transport}
\setlength{\tabcolsep}{10pt}
\begin{tabular}{llccc}
\hline\hline
System & Supercell
 & $\kappa_{\mathrm{p}}^{xx}$ & $\kappa_{\mathrm{p}}^{yy}$ & $\kappa_{\mathrm{p}}^{zz}$ \\
 & & \multicolumn{3}{c}{($\mathrm{W\,m^{-1}\,K^{-1}}$)} \\
\hline
hcp Mg  & $5\times5\times3$  & 3.43 & 3.43 & 4.62 \\
W phase & $2\times2\times2$ & 0.22 & 0.22 & 0.22 \\
\hline\hline
\end{tabular}
\end{table}

The phonon lifetimes
of the W phase are generally shorter than those of hcp Mg over a
wide frequency range, as plotted in Fig.~\ref{fig:phonon_transport}(a). 
The frequency ranges shown here correspond to those of
the phonon dispersions in Fig.~\ref{fig:phonobands}.
The corresponding mode-density distributions in the
frequency--lifetime plane, evaluated using Gaussian
kernel density estimation, are shown in Fig.~S7
of the Supplemental Material~\cite{WphaseSuppl}.

Figure~\ref{fig:phonon_transport}(b) shows the normalized
cumulative lattice thermal conductivity as a function
of the phonon group-velocity magnitude.
In the W phase, phonons with smaller group-velocity
magnitudes account for a larger fraction of the lattice
thermal conductivity than in hcp Mg.
The directional dependence for hcp Mg is shown in the Supplemental Material~\cite{WphaseSuppl}.
The shorter phonon lifetimes and lower group
velocities account for the substantially lower lattice thermal
conductivity of the W phase.
Nevertheless, the
lattice contribution is much smaller than the electronic contribution
in both phases.

\subsection{Electronic structure and electronic thermal conductivity}
At 300 K, the calculated
electronic thermal conductivities of hcp Mg are
134.1 and 154.5~W\,m$^{-1}$\,K$^{-1}$ within the basal plane and along
the $c$-axis, respectively. 
Thus, the electronic thermal conductivity is approximately 15\% higher along the $c$-axis than that within the
basal plane.
Tong \textit{et al.}~\cite{Tong2019} performed first-principles calculations of
the electronic and phonon thermal conductivities of elemental
metals, including hcp Mg. 
Wang \textit{et al.} reported electronic thermal conductivities
of 158.3 and 190.0~W\,m$^{-1}$\,K$^{-1}$ along the
$a$ and $c$ axes of hcp Mg,
respectively~\cite{Wang2023}.
For the basal-plane component, the conductivity ratio
between the present calculation and
Ref.~\cite{Wang2023}, $134.1/158.3\simeq0.85$,
is close to the corresponding average relaxation-time
ratio, $16.08/19.1\simeq0.84$.
This agreement suggests that the lower conductivity
is largely associated with the shorter relaxation time.
Despite this difference, the anisotropy ratio of 1.15 is close to their value of 1.20.
The calculated anisotropy is also consistent with an experimentally
reported electrical-resistivity ratio of $\rho_{\parallel c}/\rho_{\perp c}~=~0.84$, for single-crystal
Mg~\cite{Alderson1975}.
Including the lattice contribution, the total thermal
conductivities of hcp Mg at 300~K are 137.5 and
159.1~W\,m$^{-1}$\,K$^{-1}$ within the basal plane
and along the $c$-axis, respectively, as summarized
in Table~\ref{tab:mg_experiment}.
Their directional average is
144.7~W\,m$^{-1}$\,K$^{-1}$, approximately 7\% below
the experimental value of 156~W\,m$^{-1}$\,K$^{-1}$
for polycrystalline Mg reported by
Ho \textit{et al.}~\cite{ho1972thermal}

\begin{table}[tb]
\caption{
Calculated total thermal conductivities of hcp Mg and the W phase
at 300~K, together with the experimental value for high-purity
polycrystalline Mg reported by Ho et al..~\cite{ho1972thermal}.
For hcp Mg, the directional average is
$\bar{\kappa}_{\mathrm{tot}}
=(2\kappa_{\mathrm{tot}}^{xx}+\kappa_{\mathrm{tot}}^{zz})/3$.
The W phase is isotropic.
}
\label{tab:mg_experiment}
\begin{ruledtabular}
\begin{tabular}{lc}
Material & Thermal conductivity \\
&(W\,m$^{-1}$\,K$^{-1}$) \\
\hline
hcp Mg $\kappa_{\mathrm{tot}}^{xx}$ & 137.5 \\
hcp Mg $\kappa_{\mathrm{tot}}^{zz}$ & 159.1 \\
hcp Mg $\bar{\kappa}_{\mathrm{tot}}$ & 144.7 \\
hcp Mg Exp. Ho \textit{et al.}\cite{ho1972thermal} & 156 \\
\hline
W phase, $\kappa_{\mathrm{tot}}$ & 58.0 \\
\end{tabular}
\end{ruledtabular}
\end{table}

\begin{figure*}[!t]
    \centering
    \includegraphics[width=\textwidth]{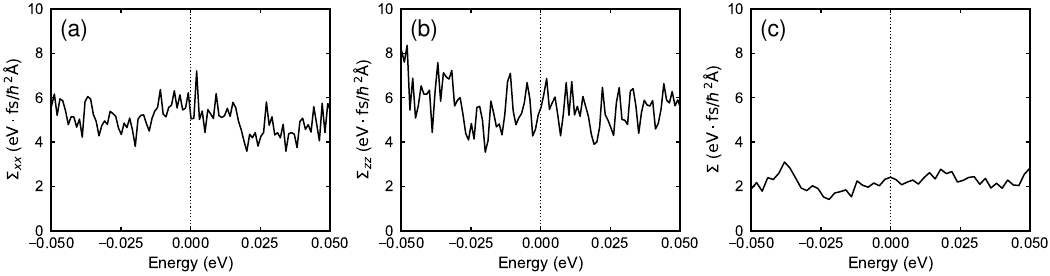}
    \caption{%
    Transport distribution functions (TDF) including
    the constant relaxation times at 300~K
    (16.08~fs for hcp Mg and 13.38~fs for the W phase)
    for (a) hcp Mg within the basal plane,
    $\Sigma_{xx}=\Sigma_{yy}$,
    (b) hcp Mg along the $c$ axis, $\Sigma_{zz}$,
    and (c) the W phase.
    The Fermi level is set to zero energy.
    }
    \label{fig:tdf}
\end{figure*}

In contrast to hcp Mg, the cubic W phase is electronically
isotropic. 
At 300~K, its electronic thermal conductivity is
57.8~W\,m$^{-1}$\,K$^{-1}$, which is lower than that of hcp Mg.
Including the lattice contribution yields a total thermal
conductivity of 58.0~W\,m$^{-1}$\,K$^{-1}$
(Table~\ref{tab:mg_experiment}).
As plotted in Fig.~\ref{fig:tdf}(c), the lower electronic thermal conductivity of the W phase is primarily due to its reduced TDF near the Fermi level.  
According to Eq.~(\ref{eq:tdf}), this reduction reflects the combined effects of the relaxation time, the reduced electronic DOS associated with the pseudogap, and the band velocities of the contributing electronic states.

\begin{figure*}[!t]
    \centering
    \includegraphics[
        width=0.72\textwidth,
        keepaspectratio
    ]{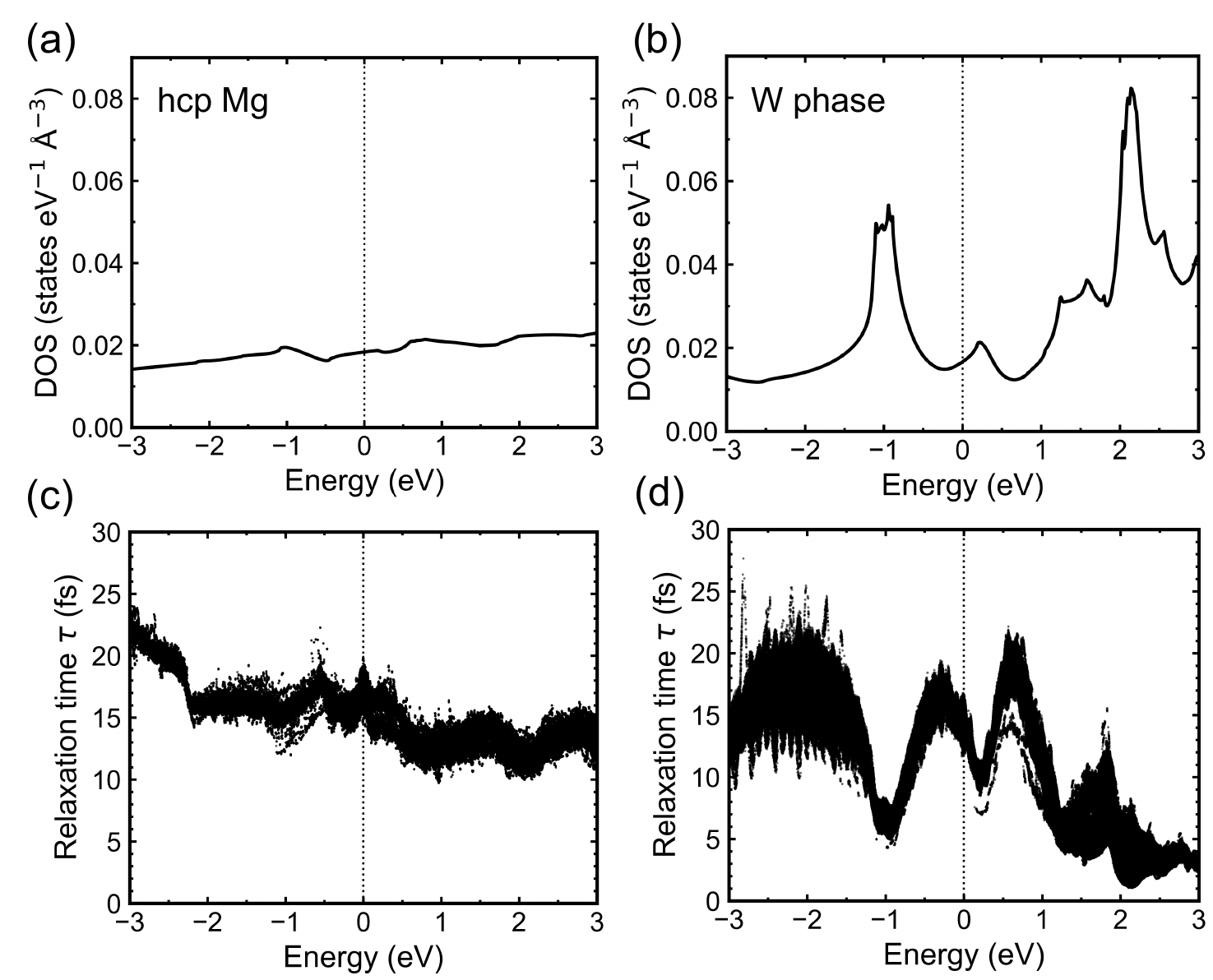}
    \caption{Electronic densities of states and state-dependent
    electron--phonon relaxation times of hcp Mg and the W phase.
    The electronic densities of states are shown for (a) hcp Mg and
    (b) the W phase, with the corresponding state-dependent electron--phonon relaxation
    times at 300 K are shown in (c) and (d), respectively.
    The energy zero is set to the Fermi level, as indicated by the
    vertical lines.}
    \label{fig:dos_tau}
\end{figure*}

\begin{figure}[!tb]
    \centering
    \includegraphics[width=0.88\columnwidth]{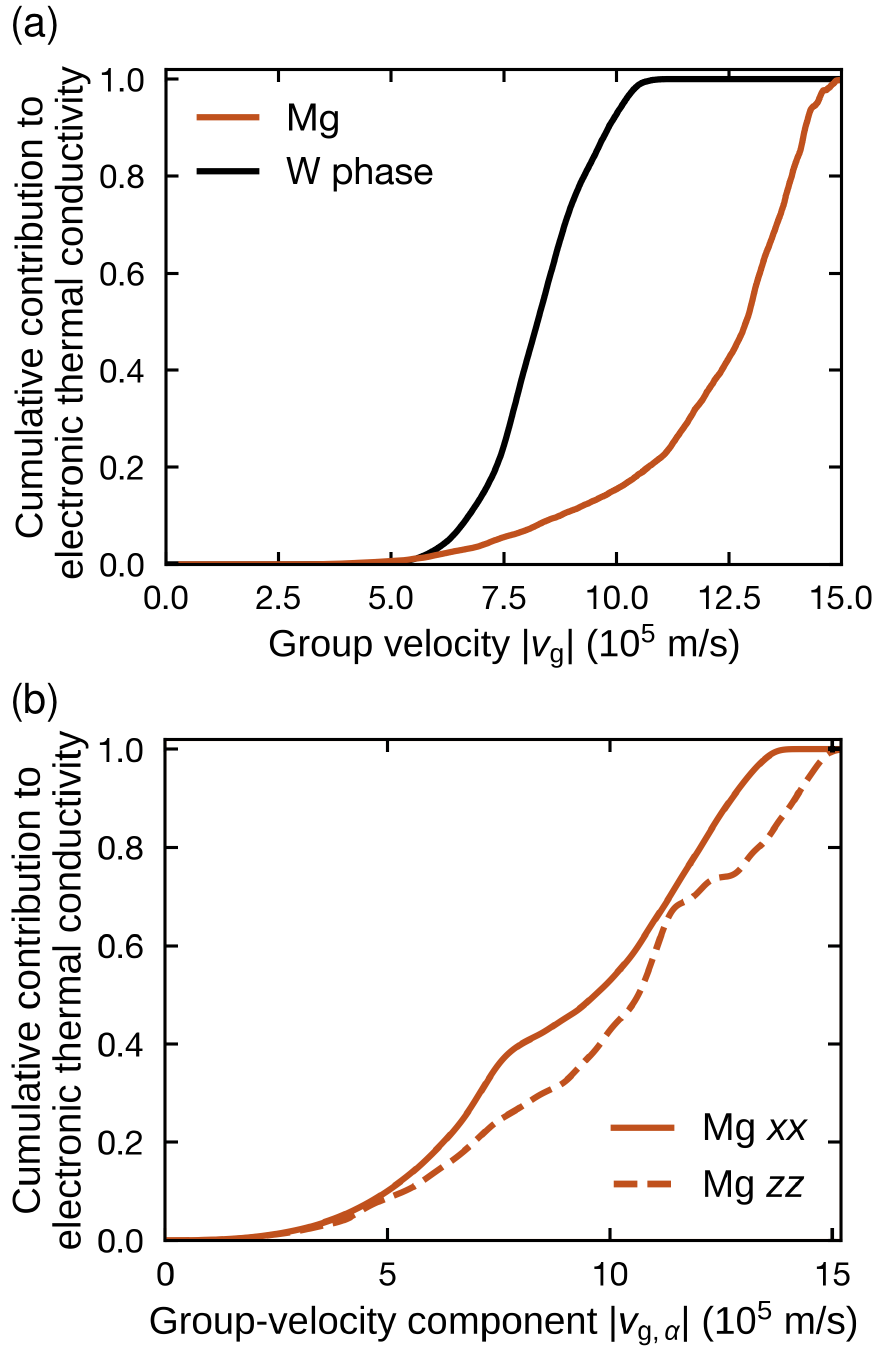}
\caption{
    Normalized cumulative contribution to $\kappa_e$ at 300~K.
(a) Comparison of hcp Mg and the W phase as a function
of the electron group-velocity magnitude $|\mathbf{v}_g|$.
 (b) Comparison of the $xx$ and $zz$ components for hcp Mg
    as functions of the corresponding velocity components
    $|v_x|$ and $|v_z|$, respectively.
    Each curve is normalized by the corresponding total
    electronic thermal conductivity.
    }
\label{fig:electron_velocity}
\end{figure}
The W phase has a pseudogap near the Fermi level, where its
electronic DOS is lower than that of hcp Mg, as shown in Figs.~\ref{fig:dos_tau}(a)
and \ref{fig:dos_tau}(b).
Pseudogaps near the Fermi level are also reported in first-principles
studies of the Mg$_3$Zn$_3$Y$_2$ W phase~\cite{ma2015wphase} and
hexagonal Zn--Mg--Y quasicrystal approximants~\cite{ishii2002approximants}.

Figure~\ref{fig:electron_velocity}(a) compares the normalized
cumulative electronic thermal conductivity as a function
of the electron group-velocity magnitude.
A larger fraction of the electronic heat current is carried by states with smaller group-velocity magnitudes in the W phase than in hcp Mg.
This trend is consistent with the smaller
weighted mean squared velocity listed in
Table~\ref{tab:kappa_factors}.
For hcp Mg, Fig.~\ref{fig:electron_velocity}(b) compares
the normalized cumulative contributions to
$\kappa_e^{xx}$ and $\kappa_e^{zz}$ as functions of
$|v_x|$ and $|v_z|$, respectively.
The $zz$ curve is shifted toward larger velocity components,
indicating that states with larger velocity components
contribute more strongly to heat transport along the $c$-axis.
The weighted mean-squared velocity is
$4.4590\times10^{11}$~m$^2$\,s$^{-2}$ along the $c$-axis,
compared with $3.8692\times10^{11}$~m$^2$\,s$^{-2}$
within the basal plane.
Their ratio of approximately 1.15 is consistent with
the electronic thermal-conductivity ratio
$\kappa_e^{zz}/\kappa_e^\parallel=154.51/134.09\simeq1.15$.

Within the CRTA, assuming the same relaxation time of
16.08~fs for both phases increases the electronic thermal
conductivity of the W phase from 57.8 to
69.5~W\,m$^{-1}$\,K$^{-1}$.
The remaining conductivity difference arises from the distinct electronic structures of the two phases.

To quantify the contributions of the electronic DOS,
carrier group velocities, and relaxation time,
we use a thermal-transport-weighted decomposition.
The thermal-transport weight at temperature $T$ is
\begin{equation}
w(E)=(E-E_F)^2
\left(-\frac{\partial f}{\partial E}\right).
\label{eq:thermal_weight}
\end{equation}
The weighted DOS per unit volume is defined as
\begin{equation}
N_{\mathrm{th}}
=
\frac{\int N_V(E)w(E)\,dE}
     {\pi^2(k_{\mathrm B}T)^2/3},
\label{eq:weighted_dos}
\end{equation}
where $N_V(E)$ is the electronic DOS per unit volume.
The denominator normalizes the thermal-transport weight,
since
$\int_{-\infty}^{\infty}w(E)\,dE
=\pi^2(k_{\mathrm B}T)^2/3$.
The weighted mean squared velocity component is
\begin{equation}
\langle v_\alpha^2\rangle_w
=
\frac{
\sum_{n\mathbf{k}}w(\varepsilon_{n\mathbf{k}})
v_{n\mathbf{k},\alpha}^{2}
}{
\sum_{n\mathbf{k}}w(\varepsilon_{n\mathbf{k}})
}.
\label{eq:weighted_velocity}
\end{equation}
We use the in-plane average
$\langle v_\parallel^2\rangle_w
=(\langle v_x^2\rangle_w+\langle v_y^2\rangle_w)/2$
and
$\kappa_e^\parallel=(\kappa_e^{xx}+\kappa_e^{yy})/2$.
Here, $\parallel$ denotes transport within the basal
plane of hcp Mg; the cubic W phase is isotropic.

Using the weighted quantities defined above,
Eq.~\eqref{eq:kappa2T} can be factorized within
the CRTA as
\begin{equation}
\kappa_e^\parallel \simeq
\frac{\pi^2 k_{\mathrm B}^2T}{3}
N_{\mathrm{th}}
\langle v_\parallel^2\rangle_w
\langle\tau_e\rangle.
\label{eq:kappa_decomposition}
\end{equation}
Table~\ref{tab:kappa_factors} lists the main factors on the right-hand side and the
resulting conductivities.
Equation~(\ref{eq:kappa_decomposition}) yields 134.15 and
57.84~W\,m$^{-1}$\,K$^{-1}$ for hcp Mg and the W phase,
respectively, agreeing with the corresponding BoltzWann
values of 134.09 and 57.80~W\,m$^{-1}$\,K$^{-1}$
to within 0.07\%.

For each of these three factors, we define the ratio of its value in the W phase to that in hcp Mg as
\begin{equation}
r_N=\frac{N_{\mathrm{th,W}}}{N_{\mathrm{th,Mg}}},
\qquad
r_v=\frac{\langle v_\parallel^2\rangle_{w,\mathrm W}}
          {\langle v_\parallel^2\rangle_{w,\mathrm{Mg}}},
\qquad
r_\tau=\langle\tau_e\rangle_{\mathrm{W}}/\langle\tau_e\rangle_{\mathrm{Mg}}
\label{eq:factor_ratios}
\end{equation}
The product of these three ratios,
$r_Nr_vr_\tau\simeq0.431$, corresponds to the electronic
thermal-conductivity ratio between the W phase and hcp Mg.
To express the relative contributions additively,
we define the logarithmic contribution of each factor as
\begin{equation}
C_i=
100\frac{\ln r_i}{\ln(r_Nr_vr_\tau)},
\qquad i=N,v,\tau,
\label{eq:log_contribution}
\end{equation}
so that $C_N+C_v+C_\tau=100\%$.
Within this decomposition, the reduction in the mean squared
velocity accounts for 68.2\% of the logarithmic conductivity
reduction, whereas the DOS and relaxation time account for
10.0\% and 21.8\%, respectively.
Thus, the smaller group-velocity components of the
heat-carrying electronic states provide the largest
contribution to the conductivity difference between
the two phases.

\begin{table*}[t]
\caption{
Thermal-transport-weighted decomposition of the electronic
thermal conductivity at 300~K.
The quantities and logarithmic contributions are defined
in the text.
The relaxation time $\langle\tau_e\rangle$ is the value used in the
BoltzWann calculation (Table~\ref{tab:transport}).
$\kappa_{e,\mathrm{prod}}^\parallel$ is evaluated from the
product of the three factors, whereas
$\kappa_{e,\mathrm{BW}}^\parallel$ is obtained from BoltzWann.
The W phase/hcp Mg row contains dimensionless ratios.
}
\label{tab:kappa_factors}
\begin{ruledtabular}
\begin{tabular}{lccccc}
System
& $N_{\mathrm{th}}$
& $\langle v_\parallel^2\rangle_w$
& $\langle\tau_e\rangle$ 
& $\kappa_{e,\mathrm{prod}}^\parallel$
& $\kappa_{e,\mathrm{BW}}^\parallel$ \\
& (states eV$^{-1}$ \AA$^{-3}$)
& (m$^2$ s$^{-2}$)
& (fs)
& (W\,m$^{-1}$\,K$^{-1}$)
& (W\,m$^{-1}$\,K$^{-1}$) \\
\hline
hcp Mg
& 0.018363
& $3.8692\times10^{11}$
& 16.08
& 134.15
& 134.09 \\
W phase
& 0.016884
& $2.1804\times10^{11}$
& 13.38
& 57.84
& 57.80 \\
W phase/hcp Mg
& 0.919
& 0.564
& 0.832
& 0.431
& 0.431 \\
Logarithmic contribution (\%)
& 10.0
& 68.2
& 21.8
& 100
& --- \\
\end{tabular}
\end{ruledtabular}

\par\smallskip
{\footnotesize
\noindent
}
\end{table*}

\begin{figure*}[!t]
    \centering
    \includegraphics[width=0.87\textwidth]{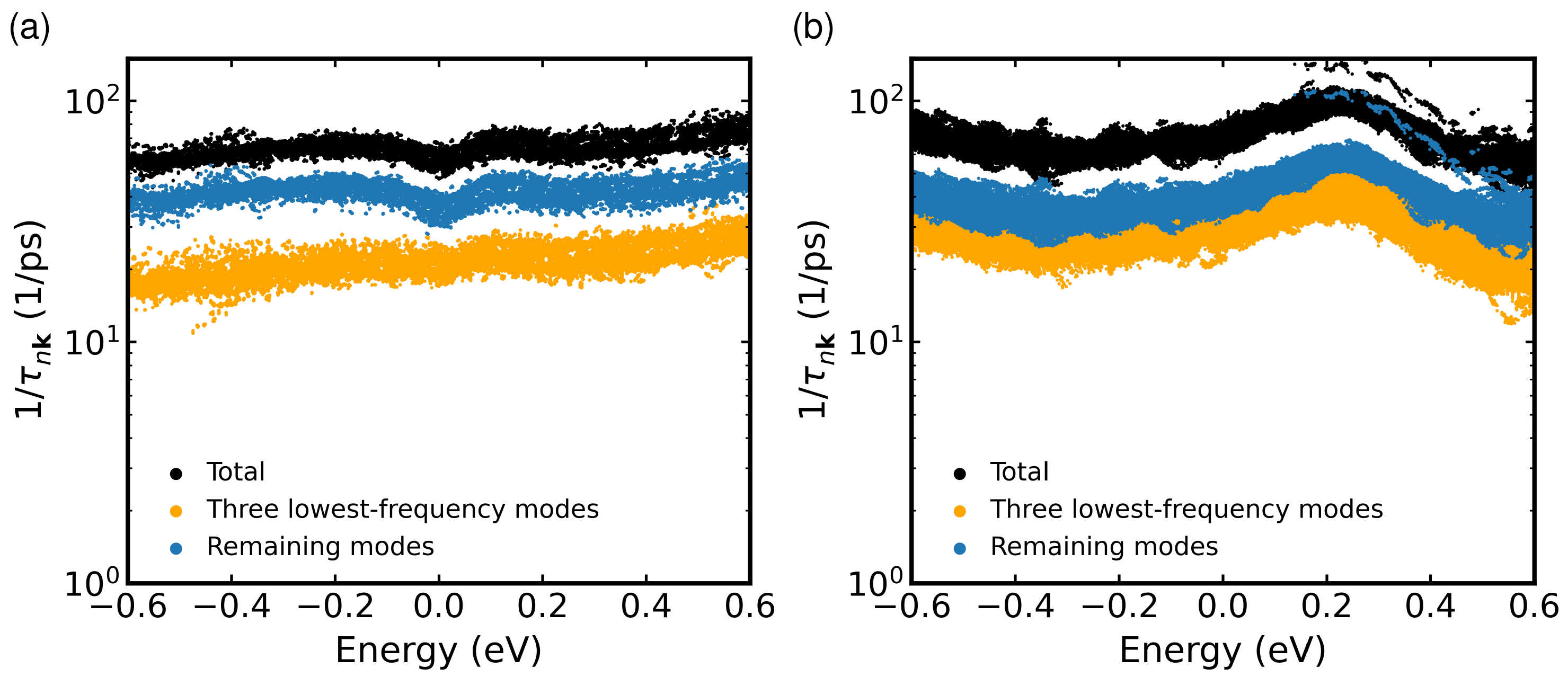}
\caption{
Electron--phonon scattering rates at 300~K for (a) hcp Mg and (b) the W phase.
The total rate is decomposed into contributions from
the three lowest-frequency phonon modes at each
$\mathbf q$ point (acoustic at $\Gamma$) and from the remaining modes.
The energy zero is set to the Fermi level.}
    \label{fig:scattering}
\end{figure*}

\subsection{Origin of the electron--phonon relaxation time}
The W phase generally has shorter electron--phonon relaxation
times near the Fermi level than hcp Mg, despite its lower DOS
[Figs.~\ref{fig:dos_tau}(c) and \ref{fig:dos_tau}(d)].
We next examine the contribution of electron--phonon scattering to the
difference in electronic thermal conductivity.
As listed in Table~\ref{tab:transport}, the weighted-average
relaxation times $\langle\tau_e\rangle$ at 300 K are 16.08 fs for hcp Mg and 13.38 fs for
the W phase.

\begin{table}[tb]
\centering
\caption{
Calculated electron--phonon coupling parameters,
weighted-average relaxation times $\langle\tau_e\rangle$,
and electronic thermal conductivities at 300~K.
The values from Wang \textit{et al.}  and Tong \textit{et al.} are for hcp Mg.
}
\label{tab:transport}
\begin{tabular}{lccrrr}
\hline\hline
& $\lambda$
& $\langle\tau_{\mathrm{e}}\rangle$
& $\kappa_{\mathrm{e}}^{xx}$
& $\kappa_{\mathrm{e}}^{yy}$
& $\kappa_{\mathrm{e}}^{zz}$\\
& & (fs)
& \multicolumn{3}{c}{(W\,m$^{-1}$\,K$^{-1}$)} \\
\hline
hcp Mg
& 0.23 & 16.08 & 134.1 & 134.1 & 154.5 \\
Wang~\textit{et al.} ~\cite{Wang2023}
& 0.26 & 19.1 & 158.3 & 158.3 & 190.0 \\
Tong~\textit{et al.} ~\cite{Tong2019}
& 0.25 & ---
& \multicolumn{3}{c}{$178.2^{*}$} \\
W phase
& 0.30 & 13.38 & 57.8 & 57.8 & 57.8 \\
\hline\hline
\end{tabular}

\par\smallskip
{\footnotesize
\noindent
${}^{*}$Reported without directional components in
Table~I of Ref.~\cite{Tong2019}.\par
}
\end{table}

For comparable electron--phonon matrix elements and phonon spectra,
a lower density of available final electronic states would tend to lower the
scattering rate and lengthen the relaxation time~\cite{Lee2023EPW}.
In particular, an approximately inverse relationship between the DOS and the
energy-dependent relaxation time has been reported for
YbAl$_3$~\cite{liang2017ybal3}. The shorter relaxation times in the
W phase motivate a comparison of how the electron--phonon coupling
is distributed over phonon frequencies in the two phases.

To examine the origin of the shorter relaxation time in
the W phase, Fig.~\ref{fig:scattering} shows the
electron--phonon scattering rates at 300~K, resolved
into contributions from the three lowest-frequency
phonon modes at each $\mathbf{q}$ point and from
the remaining modes.
At $\Gamma$, the three lowest-frequency modes
correspond to the acoustic modes.
The remaining modes dominate the total scattering rate
in both phases.
However, the contribution from the three lowest-frequency
modes is larger in the W phase than in hcp Mg and
accounts for much of the difference in scattering rates
between the two phases.
These results indicate that low-frequency phonons
contribute substantially to the enhanced electron--phonon
scattering in the W phase.

To further investigate this low-frequency contribution, Fig.~\ref{fig:phonobands} compares the Eliashberg spectral functions of the two phases. In contrast to the scattering-rate plots, which resolve the electron-energy dependence,
$\alpha^2F(\omega)$ describes the distribution of the
Fermi-surface-averaged electron--phonon interaction over phonon
frequencies. It can be integrated to obtain the electron–phonon coupling parameter:
\begin{equation}
\lambda = 2\int_0^\infty \frac{\alpha^2F(\omega)}{\omega}\,d\omega .
\label{eq:lambda_ep} 
\end{equation}
The calculated $\lambda$ value is 0.23 for hcp Mg and 0.30 for the W phase, indicating that the latter has a stronger electron--phonon interaction.

In the high-temperature limit, the electron--phonon scattering rate
near the Fermi level is related to the coupling parameter by
$\tau^{-1}\simeq2\pi\lambda k_{\mathrm B}T/\hbar$
~\cite{Allen1978, hartnoll2022planckian}.
At 300~K, the ratio of the inverse effective relaxation times is
$\langle\tau_e\rangle_{\mathrm{Mg}}/
\langle\tau_e\rangle_{\mathrm W}
=16.08/13.38\simeq1.20$, which is
comparable to
$\lambda_{\mathrm W}/\lambda_{\mathrm{Mg}}
=0.30/0.23\simeq1.30$.
The corresponding relaxation times,
$\hbar/(2\pi\lambda k_{\mathrm B}T)$,
are 17.6~fs for hcp Mg and 13.5~fs for the W phase, which are within about 10\% of the calculated values of
16.08 and 13.38~fs, respectively.
This agreement is approximate because 300~K is outside the strict
high-temperature limit.
Here, $\langle\tau_e\rangle$ is an energy-weighted average of quasiparticle relaxation times.
The comparison nevertheless supports the consistency between
the larger $\lambda$ and the shorter relaxation time of the W phase.

The W phase has a greater spectral weight at low phonon frequencies.
The $1/\omega$ weighting in Eq.~\eqref{eq:lambda_ep} enhances the
contribution of this spectral weight to $\lambda$.
This enhanced low-frequency contribution
is consistent with the higher electron--phonon scattering rates and
shorter weighted-average relaxation time of the W phase, despite its lower electronic DOS near the Fermi level.

\section{Conclusion}
We have investigated the electronic and lattice thermal
transport properties of hcp Mg and the W phase using first-principles calculations.
Electronic heat conduction dominates in both phases.
At 300~K, the electronic thermal conductivity is
134.1~W\,m$^{-1}$\,K$^{-1}$ within the basal plane of hcp Mg
and 57.8~W\,m$^{-1}$\,K$^{-1}$ for the W phase,
whereas the corresponding lattice contributions are
3.43 and 0.22~W\,m$^{-1}$\,K$^{-1}$.
The lower lattice thermal conductivity of the W phase
is associated with shorter phonon lifetimes and smaller
group velocities of the heat-carrying modes.

The W-phase/hcp-Mg electronic thermal-conductivity ratio,
using the basal-plane conductivity of hcp Mg as the
reference, is approximately 0.431.
A thermal-transport-weighted decomposition identifies
the reduction in the weighted mean squared electron
group-velocity component as the largest contribution.
Within the logarithmic decomposition, the group-velocity,
DOS, and relaxation-time factors account for
68.2\%, 10.0\%, and 21.8\% of the reduction, respectively.
For hcp Mg, the larger weighted mean-squared
group-velocity component along the $c$-axis is consistent
with its higher electronic thermal conductivity
in that direction.

Despite its lower DOS near the Fermi level, the W phase
has a shorter electron--phonon relaxation time than hcp Mg.
Its enhanced low-frequency Eliashberg spectral weight
and larger electron--phonon coupling parameter are
consistent with this shorter relaxation time.
These results show that the reduced DOS does not
necessarily lead to weaker electron--phonon scattering.
The lower electronic thermal conductivity of the W phase
is governed primarily by the smaller group velocities
of the heat-carrying electronic states, with its shorter
relaxation time providing an additional reduction.
\begin{acknowledgments}
We thank Y. Wang, A. Wang, S-I. Inoue, T. Oguchi, and Y. Kawamura for helpful discussions.
This work was supported by the Acquisition, Technology \& Logistics
Agency (ATLA), Japan, through the Innovative Science and Technology
Initiative for Security (Grant No.~JPJ004596 and JPJ013268).
N.M. was supported by the Nittetsu Mining Scholarship Foundation.
This research was conducted in part using the Miyabi-G computational resources provided by the Multidisciplinary Cooperative Research Program at the Center for Computational Sciences, University of
Tsukuba, Japan.
Computational resources were also provided under the General Projects
category by the Research Institute for Information Technology,
Kyushu University, Japan.
\end{acknowledgments}
\section*{Data Availability}
Selected input and output files from the calculations are openly available on Zenodo~\cite{WphaseData}.
\bibliography{library2}
\end{document}


\title{Supplemental Material for
``Electron–Phonon Scattering and Thermal Transport in hcp Mg and the Mg–Zn–Y W Phase''}

\author{Nonoka Mikita}
\affiliation{
Department of Materials Science,
Graduate School of Science and Technology, Kumamoto University, Kumamoto, 860-8555, Japan
}%
\author{Takao Tsumuraya}\email[Corresponding author: ]{tsumu@kumamoto-u.ac.jp}
\affiliation{
Department of Materials Science,
Graduate School of Science and Technology, Kumamoto University, Kumamoto, 860-8555, Japan
}%
\affiliation{%
Magnesium Research Center, Light Metals Research Hub, Kumamoto University, Kumamoto 860-8555, Japan
}%
\maketitle
\section{1.~Atomic configurations of W-phase}
The configurational mixing free energy per atom of the
homogeneous disordered phase is evaluated within the
Bragg--Williams approximation as
\begin{equation}
f_{\mathrm{dis}}(x,T)
=
\Delta e_{\mathrm{CE,random}}(x)
-
T s_{\mathrm{conf}}(x),
\label{eq:disorder_free_energy}
\end{equation}
where $x$ is the Zn occupancy fraction at the
$8\mathrm{c}$ sites.
The random-occupation CE mixing energy per atom is
\begin{equation}
\Delta e_{\mathrm{CE,random}}(x)
=
\sum_n m_n J_n(1-2x)^{O_n},
\label{eq:random_ce_energy}
\end{equation}
where $m_n$, $J_n$, and $O_n$ are the multiplicity,
effective cluster interaction, and order of cluster $n$,
respectively.
The sum includes the constant term.
The occupation variables are assigned values of
$+1$ for Mg and $-1$ for Zn, giving the random
correlation $(1-2x)^{O_n}$.

The CE models are fitted to mixing energies normalized
by the total number of atoms.
Thus, $\Delta e_{\mathrm{CE,rand}}$ is already expressed
per atom and requires no further division by the
number of atoms.
Only the $8\mathrm{c}$ sites contribute to the
configurational entropy.
The ideal configurational entropy per atom is
\begin{equation}
s_{\mathrm{conf}}(x)
=
-\frac{N_{\mathrm{mix}}}{N_{\mathrm{total}}}
k_{\mathrm B}
\left[x\ln x+(1-x)\ln(1-x)\right].
\label{eq:config_entropy}
\end{equation}
Here, $N_{\mathrm{mix}}$ and $N_{\mathrm{total}}$
are the numbers of mixing sites and total atoms,
respectively.
Because the $8\mathrm{c}$ sites account for half
of all atoms,
$N_{\mathrm{mix}}/N_{\mathrm{total}}=1/2$.
Accordingly,
\begin{equation}
f_{\mathrm{dis}}(x,T)
=
\Delta e_{\mathrm{CE,rand}}(x)
+
\frac{k_{\mathrm B}T}{2}
\left[x\ln x+(1-x)\ln(1-x)\right].
\label{eq:disorder_free_energy_explicit}
\end{equation}

\begin{figure}[bhtp]
    \centering
    \includegraphics[width=0.7\linewidth, keepaspectratio]{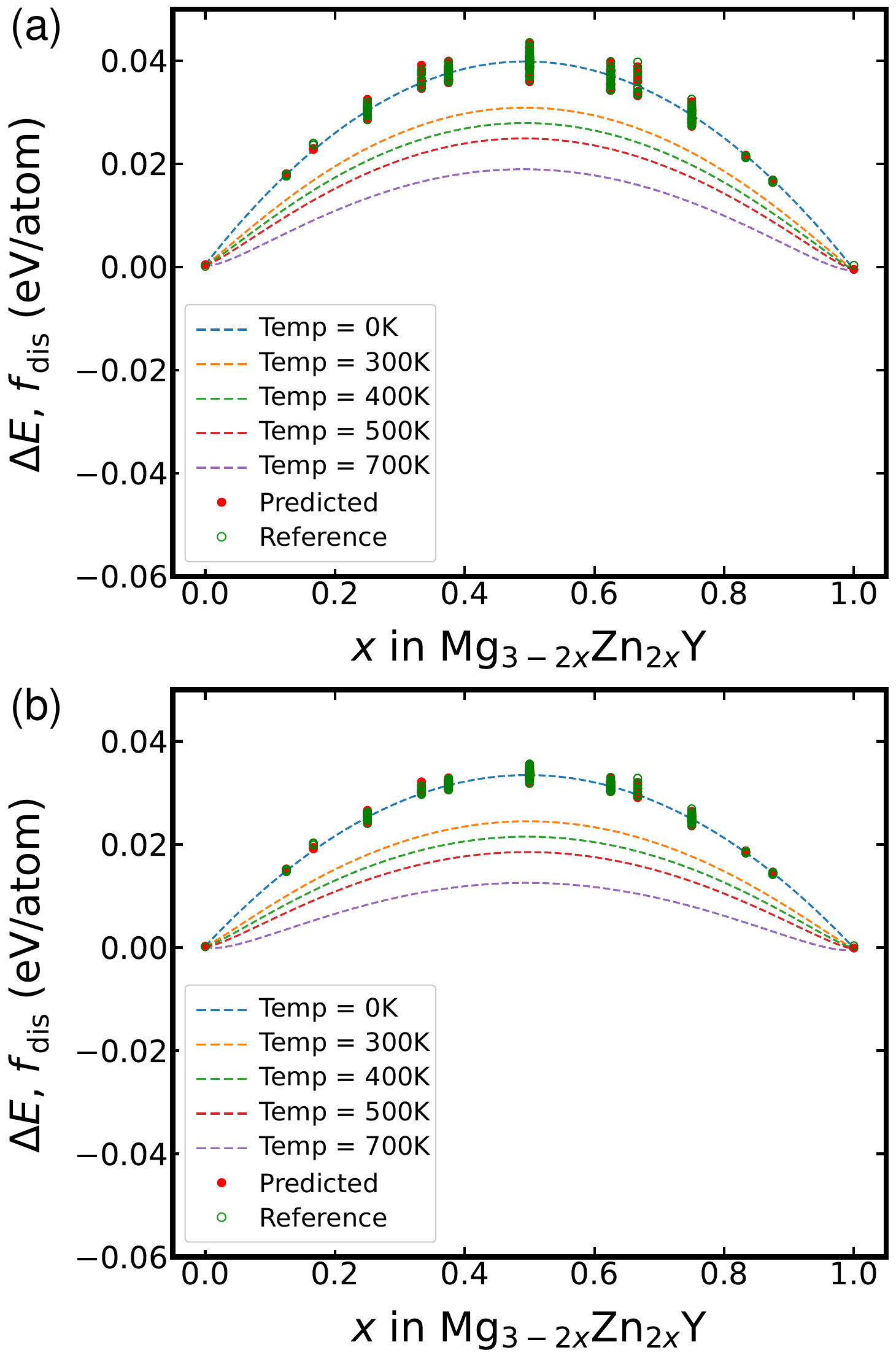}
\caption{\ce{Zn} concentration dependence of mixing energy, $\Delta$$E$ ($x$), in
\ce{Mg_{3-2x}Zn_{2x}Y} calculated with the (a) PBEsol and (b) PBE functionals.
Red circles represent the mixing energies
predicted by the cluster expansion (CE) method, and the green circles represent the DFT training
data.
Dashed curves indicate configurational mixing free energies at 0, 300, 400, 500, and 700~K, where $x$ = 1 indicates complete substitution of 8c sites by \ce{Zn}.}
    \label{fig:cluster_PBEsol_PBE}
\end{figure}

The vertical axis of Fig.~\ref{fig:cluster_PBEsol_PBE} is the mixing energy per atom of a configuration with Zn concentration $x$ on the $8c$ sites relative to the two end members, Mg$_3$Y ($x=0$) and MgZn$_2$Y ($x=1$):
\begin{equation}\label{eq:dE}
\Delta E(x) = \frac{E_{\mathrm{tot}}\!\left(\mathrm{Mg}_{3-2x}\mathrm{Zn}_{2x}\mathrm{Y}\right)
- \left[\,x\,E_{\mathrm{tot}}\!\left(\mathrm{MgZn_2Y}\right)
+ (1-x)\,E_{\mathrm{tot}}\!\left(\mathrm{Mg_3Y}\right)\right]}{N_{\mathrm{total}}},
\end{equation}
where $E_{\mathrm{tot}}$ is the total energy of the cell containing $N_{\mathrm{total}}$ atoms.
Thus $\Delta E=0$ at both end members, and $\Delta E>0$ means that the configuration is unstable against phase separation into the two end members.
In Fig.~\ref{fig:cluster_PBEsol_PBE}, the red circles represent the mixing energies
predicted by the cluster expansion (CE) method, and the green circles represent the DFT training
data. All ordered configurations have positive mixing energies relative to the two end members, indicating that the system tends toward phase separation.

\begin{figure}[htbp]
    \centering
    \includegraphics[width=0.7\linewidth, keepaspectratio]{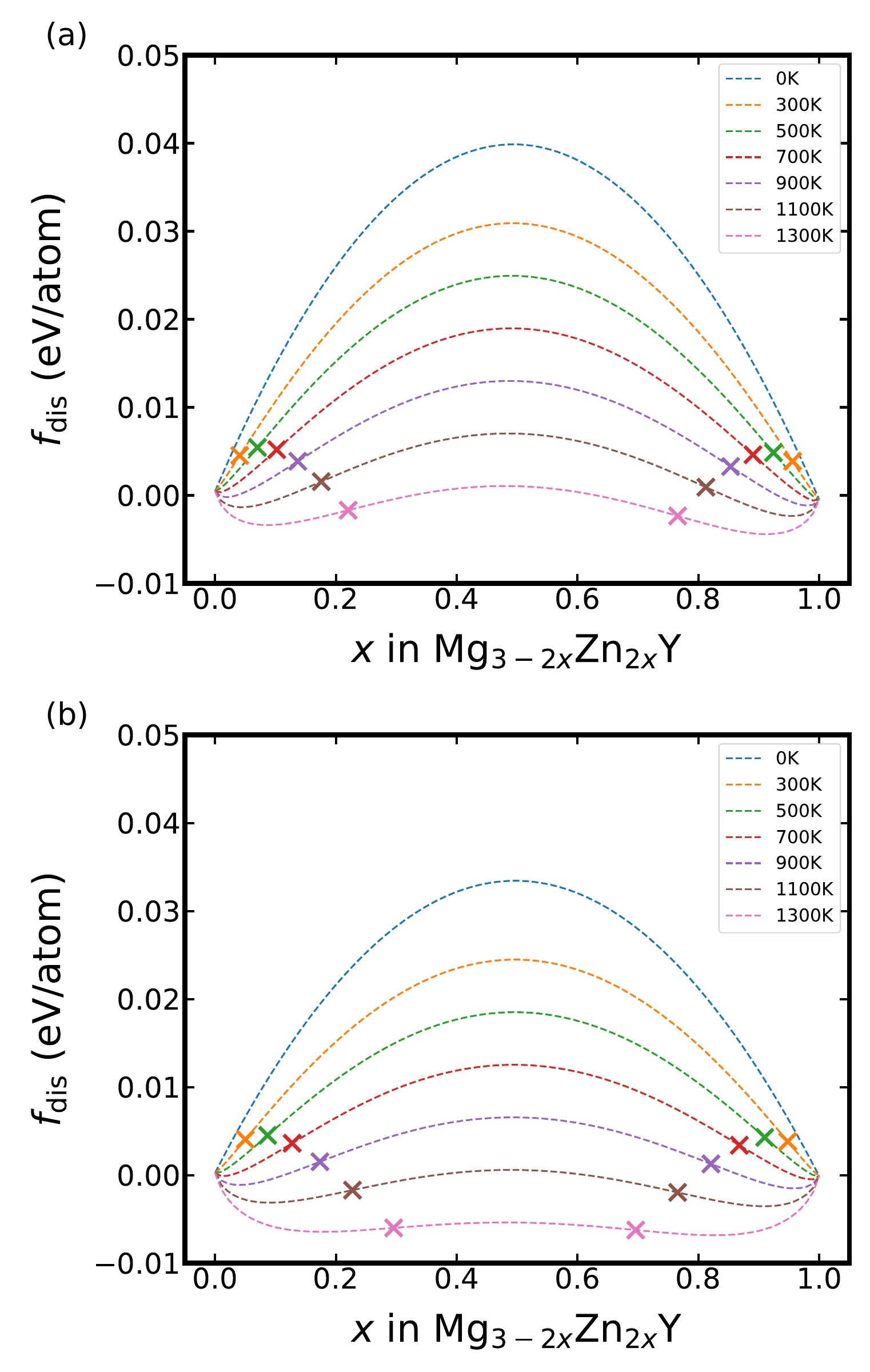}
\caption{Configurational mixing free energies per atom,
$f_{\mathrm{dis}}(x,T)$, of the homogeneous disordered
phase calculated within the Bragg--Williams approximation using (a) PBEsol and (b) PBE functional.
The crosses mark the chemical spinodal boundaries,
where $\partial^2 f_{\mathrm{dis}}/\partial x^2=0$.
Between these boundaries, the curvature is negative.}
    \label{fig:disorder}
\end{figure}

Figure~\ref{fig:disorder} shows the configurational
mixing free energy of the homogeneous disordered phase.
The crosses indicate the chemical spinodal boundaries,
where $\partial^2 f_{\mathrm{dis}}/\partial x^2=0$.
Between these boundaries, the free energy has negative
curvature, indicating that the homogeneous disordered
phase is unstable against small composition fluctuations
within the Bragg--Williams approximation.
At 300~K, this region extends from $x=0.0408$ to $0.9560$
for PBEsol and from $x=0.0501$ to $0.9480$ for PBE.
Although configurational entropy lowers the mixing free energy
below zero at some compositions at 1100 and 1300~K,
the region of negative curvature becomes narrower but is
still present at 1300~K for both functionals.

\subsection{DFT calculations for the cluster expansion}
Total energies of all enumerated configurations were calculated using
\textsc{Quantum ESPRESSO 6.8}~\cite{QE2009,QE2017} with the PBEsol~\cite{pbesol08}
and PBE~\cite{GGA_PBE} functionals and GBRV ultrasoft
pseudopotentials~\cite{GBRV2014}.
The plane-wave cutoffs for the wave functions and the charge density were
45 and 360~Ry, respectively, with a $\mesh{8}{8}{8}$ $\mathbf{k}$-point mesh
and a total-energy convergence threshold of $10^{-8}$~Ry.
The parent structure was the primitive cell of MgZn$_2$Y
(space group $Fm\bar{3}m$, $a=4.887$~\AA\ for the primitive cell, i.e.\
$a=6.91$~\AA\ for the 16-atom conventional cell) with all $8c$ sites occupied by Zn.
Configurations were enumerated in supercells containing
up to four primitive cells using the Hart--Forcade
algorithm~\cite{Hart08,Hart09} as implemented in
\textsc{icet}~\cite{2019icet}, yielding 229
symmetry-distinct configurations.
For each configuration, the lattice constant used in the
DFT calculation is set to the composition-dependent value
given by Eq.~\eqref{lattice_pbe} for PBE or
Eq.~\eqref{lattice_pbesol} for PBEsol.
The resulting energies are used to train the CE models.

\subsection{Cluster space and regression.}
The cluster space was constructed with \textsc{icet}~\cite{2019icet}, with cutoff radii of
15.0~\AA\ for pairs and 6.0~\AA\ for triplets and quadruplets.
The 4$a$ and 4$b$ sites were fixed to Y and Mg, respectively, and the 8$c$
site was treated as a Mg/Zn mixed site.
The effective cluster interactions were determined by Bayesian ARD
regression~\cite{tipping2001sparse} as implemented in \textsc{scikit-learn}.
The fitting errors are listed in Table~\ref{tab:cefit}.

\begin{figure}[htbp]
    \centering
    \includegraphics[width=0.8\linewidth, keepaspectratio]{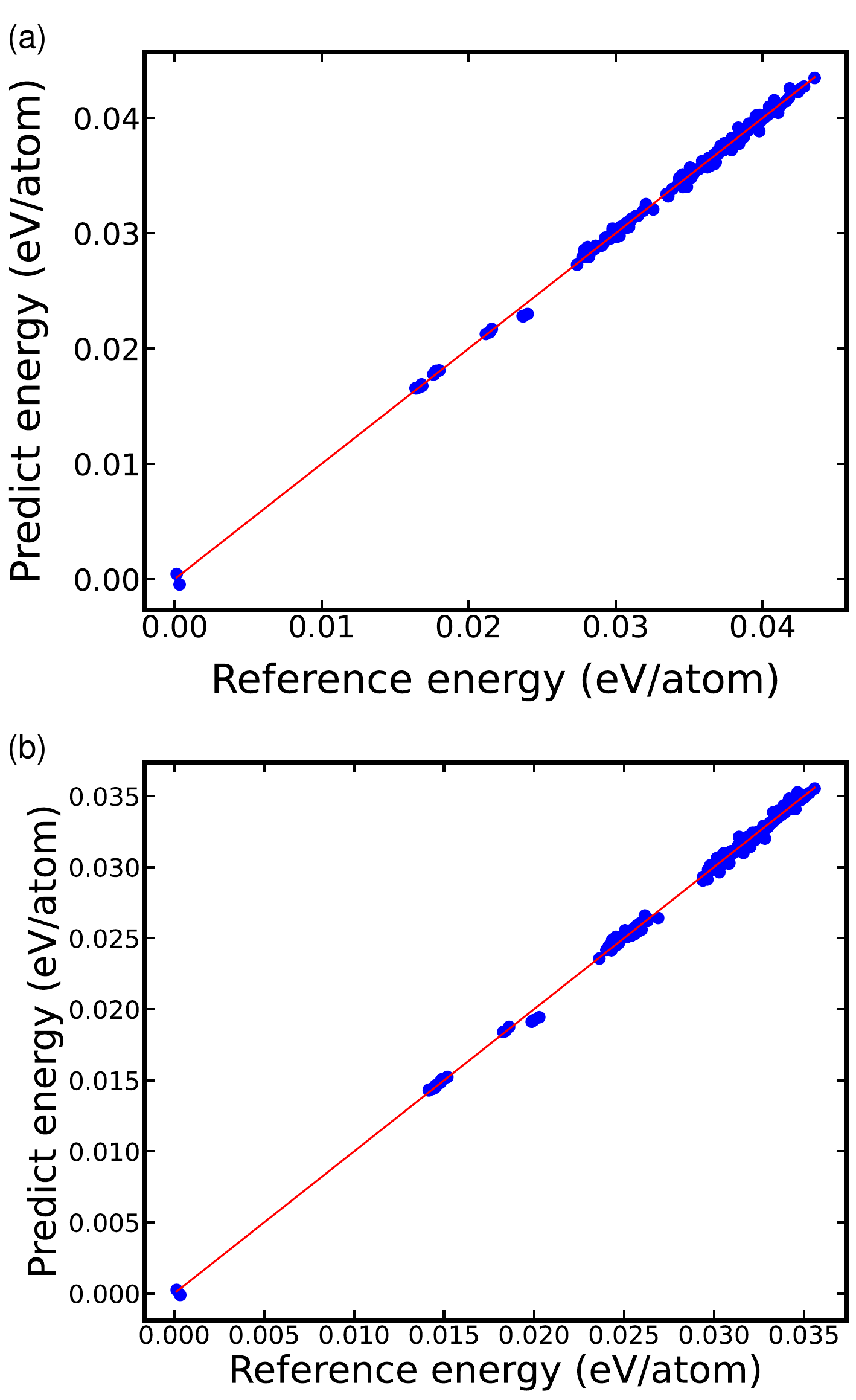}
\caption{Energies predicted by the cluster expansion versus reference DFT energies
for (a) the PBEsol functional and (b) the PBE functional. The red line indicates perfect agreement.}
    \label{fig:cefit}
\end{figure}

\begin{table}[htbp]
\caption{Training accuracy of the cluster-expansion models.
RMSE and $R^2$ are evaluated on the 229 configurations
used for fitting.}
\label{tab:cefit}
\begin{tabular}{lcccc}
\hline\hline
Functional & Number of structures & $R^2$ & RMSE (meV/atom) & Number of Non-zero coeff. \\
\hline
PBEsol & 229 & 0.99826 & 0.291 & 25/33 \\
PBE    & 229 & 0.99832 & 0.239 & 25/33 \\
\hline\hline
\end{tabular}
\end{table}

\subsection{Composition-dependent lattice constant}
We use composition-dependent lattice parameters to account
for the variation in equilibrium volume with composition.
In the initial calculations, the lattice constant of all configurations is
fixed at that of the parent structure ($a = 6.911$~\AA\ for the conventional cell). The parent structure is the primitive cell (\ce{MgZn2Y}) of
\ce{Mg4Zn8Y4}, the conventional cell in which all the 8$c$ sites are occupied by Zn. 
However, the lattice constant of the W phase depends on the Zn content.
To reflect the composition dependence of the lattice constant in the DFT
energies, we determine a composition-dependent lattice constant as follows.

\begin{figure}[htbp]
    \centering
    \includegraphics[width=0.85\linewidth,keepaspectratio]{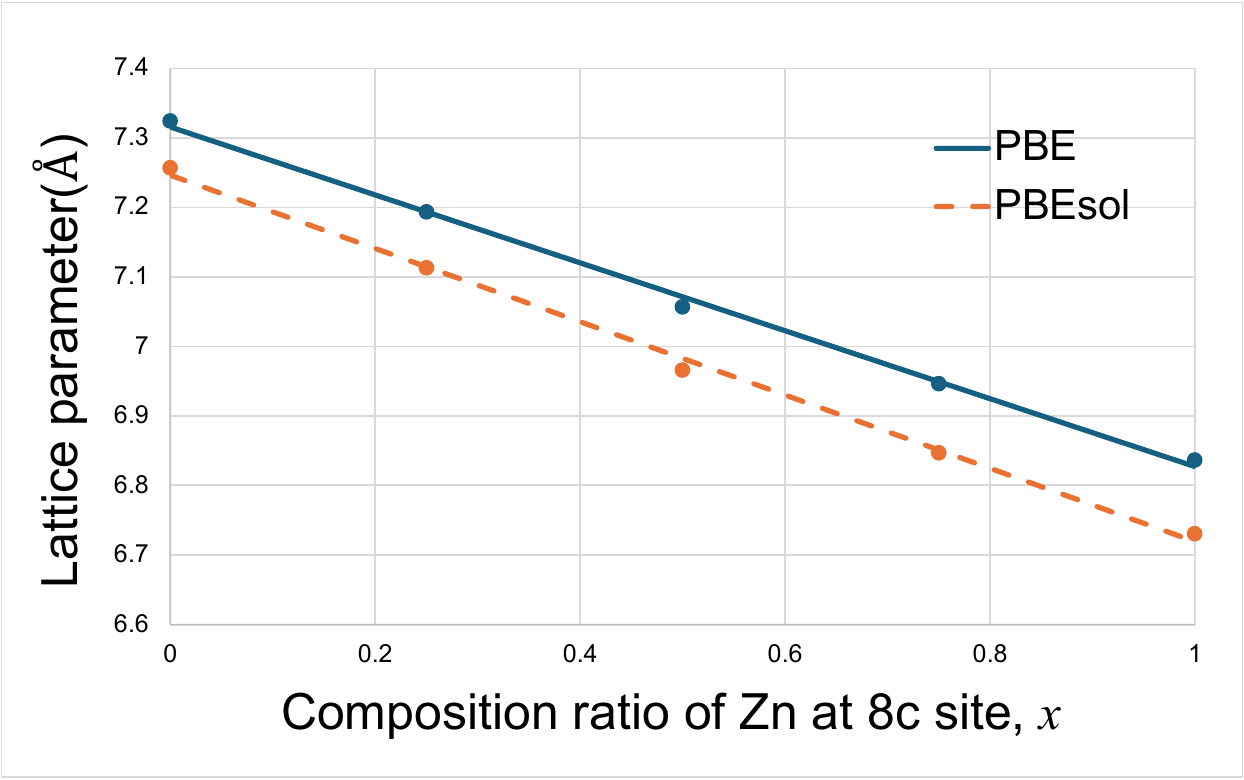}
    \caption{
    Composition dependence of the relaxed
    lattice parameter $a$ calculated using PBE and PBEsol.
    Symbols represent the values listed in
    Table~\ref{tab:lattice_relax}.
    Lines are linear fits according to Vegard's law,
    given by Eqs.~\eqref{lattice_pbe}
    and \eqref{lattice_pbesol}.
    Here, $x$ is the Zn occupancy fraction at the 8$c$ sites.
    }
    \label{latticefig}
\end{figure}

From the energies obtained in the initial calculations, we select the 
lowest-energy configuration at each of the five compositions, $x =$ 0, 0.25, 0.5, 0.75, and 1. 
We relax both the cell and the atomic positions of these five structures.
Table~\ref{tab:lattice_relax} lists the space groups and the relaxed lattice constants $a$, converted to the conventional cell of these structure. 
The lattice constants vary linearly with $x$, and linear fits give
\begin{align}
\label{lattice_pbe}
a_{\mathrm{PBE}}    &= -0.4885\,x + 7.315~\text{\AA}\quad (R^2=0.997),\\
\label{lattice_pbesol}
a_{\mathrm{PBEsol}} &= -0.5269\,x + 7.246~\text{\AA}\quad (R^2=0.996).
\end{align}
as shown in Fig.~\ref{latticefig}.

For each of the 229 enumerated configurations, the lattice
parameter was set to the composition-dependent value
given by Eq.~\eqref{lattice_pbe} for PBE or
Eq.~\eqref{lattice_pbesol} for PBEsol.
The resulting DFT energies were used to train the CE models.
For each exchange-correlation functional, a common cluster basis was constructed
using a reference primitive cell with the lattice parameter
corresponding to $x=0.5$.
The corresponding conventional cell lattice parameters
are 7.071~\AA\ for PBE and 6.982~\AA\ for PBEsol.
The correlation functions were evaluated separately
for each configuration using this common basis.

In the initial calculations, the intermediate configurations have negative mixing energies. In contrast, with the composition-dependent lattice constant, all intermediate configurations have positive mixing energies. 
The fully relaxed configurations also have positive mixing energies.

\begin{table}[htbp]
\caption{
Space groups and lattice parameters of the enumerated
Mg$_{3-2x}$Zn$_{2x}$Y structures selected as training data for the
cluster expansion, where $x$ is the fraction of the 8$c$ sites
occupied by Zn.
Each structure was relaxed with PBE and PBEsol while preserving the
listed space group.
The lattice parameter $a$ is that of a cubic conventional cell with
the same volume as the relaxed structure.
Linear fits to these values are shown in Fig.~\ref{latticefig} and
given by Eqs.~(\ref{lattice_pbe}) and (\ref{lattice_pbesol}).
}
\label{tab:lattice_relax}
\centering
\begin{tabular}{cccc}
\hline\hline
 & & \multicolumn{2}{c}{$a$ (\AA)} \\
\cline{3-4}
$x$ & Space group & PBE & PBEsol \\
\hline
0.00 & $P1$         & 7.324 & 7.256 \\
0.25 & $P1$         & 7.193 & 7.113 \\
0.50 & $F\bar{4}3m$ & 7.057 & 6.966 \\
0.75 & $P1$         & 6.946 & 6.847 \\
1.00 & $Fm\bar{3}m$ & 6.836 & 6.731 \\
\hline\hline
\end{tabular}
\end{table}

\subsection{Effective cluster interactions}
\begin{figure}[bp]
    \centering
    \includegraphics[width=\linewidth]{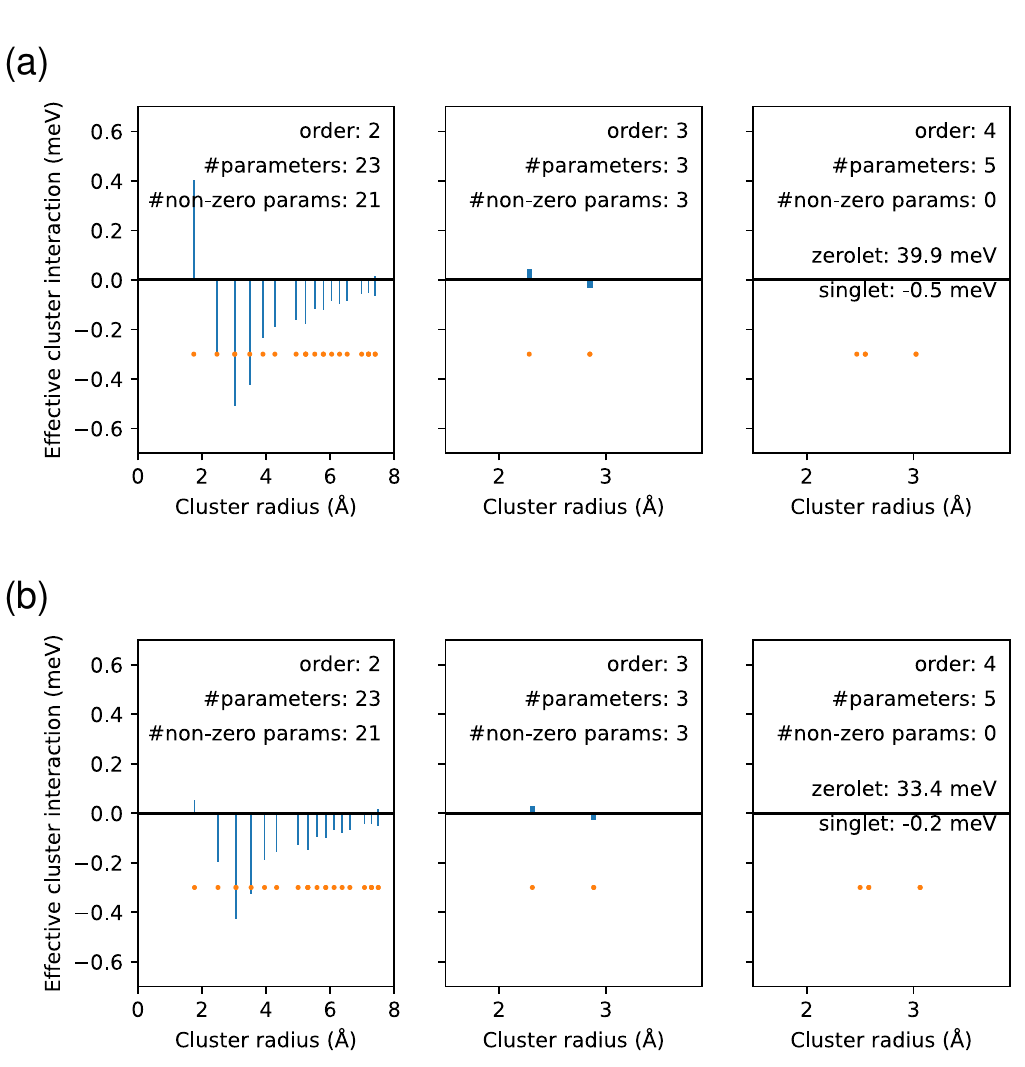}
\caption{Effective cluster interactions (ECIs) of (a) the PBEsol and (b) the PBE
cluster-expansion models as a function of the cluster radius, for pairs
(left), triplets (center), and quadruplets (right).}
    \label{fig:eci}
\end{figure}

The ECIs obtained by the Bayesian ARD regression are shown in
Fig.~\ref{fig:eci}.
Among the 31 cluster ECIs (23 pairs, 3 triplets, and 5 quadruplets), 24 are
nonzero (21 pairs and 3 triplets), and all quadruplet ECIs are zero.
The pair ECIs are predominantly negative, which favors phase separation of the
ordered configurations, in agreement with the positive mixing energies
in Fig.~\ref{fig:cluster_PBEsol_PBE}.
The zerolet ECIs are 39.9 and 33.4~meV for PBEsol and PBE, respectively.

\paragraph{Structure relaxation and heats of formation.}
To calculate the heats of formation, the convex hull obtained from the first
CE model was used to select the five hull structures and the 16 structures
within 5~meV/atom of the hull (21 structures in total).
These structures were fully relaxed, including the lattice parameters
(cutoffs of 55 and 360~Ry for the wave functions and the charge density,
and a $\mesh{12}{12}{12}$ $\mathbf{k}$-point mesh).
The formation energies shown in the main text were evaluated from the total
energies of these relaxed structures, referenced to the elemental hcp phases.

\section{2. Validation of phonon interpolation}

\begin{figure}[htbp]
    \centering
    \includegraphics[width=0.85\linewidth,keepaspectratio]{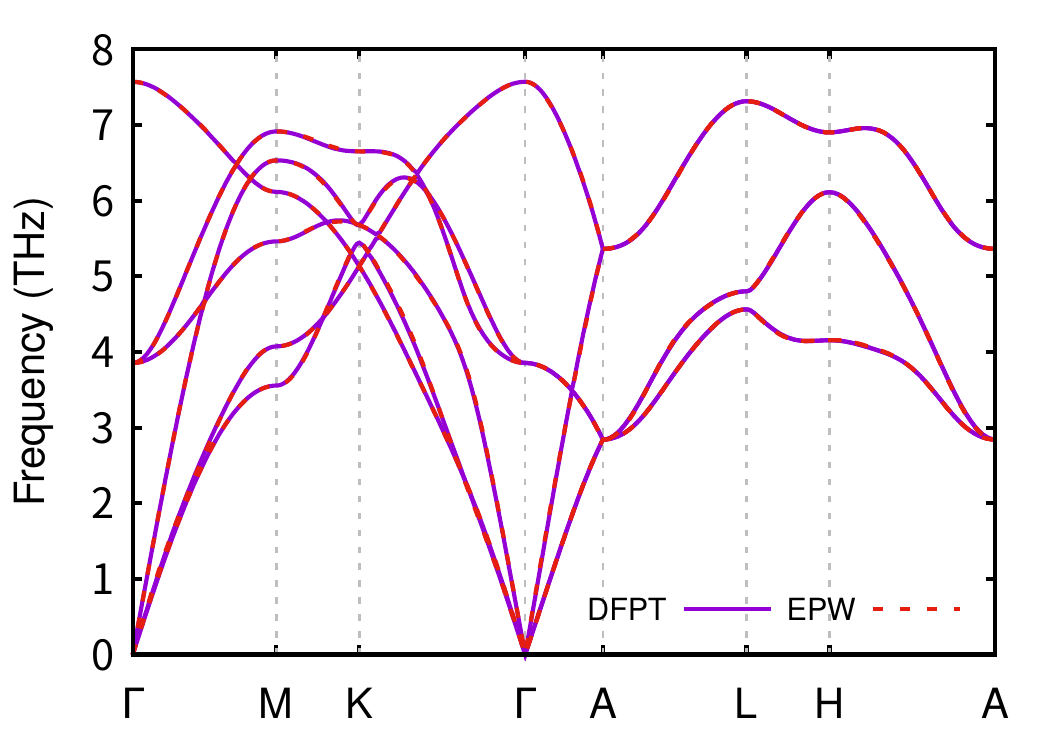}
    \caption{Phonon dispersion of hcp Mg calculated using density-functional perturbation theory (solid lines) and by EPW interpolation (dashed lines).}
    \label{phononband_Mg}
\end{figure}

\begin{figure}[htbp]
    \centering
\includegraphics[width=0.85\linewidth,keepaspectratio]{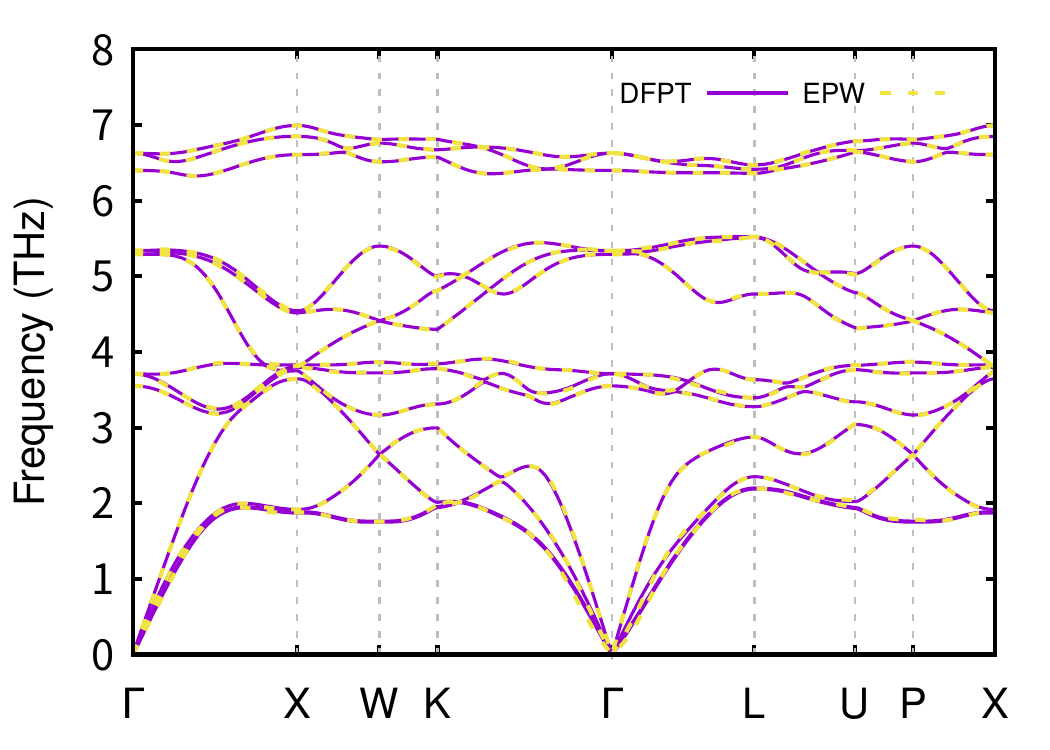}
    \caption{Phonon dispersion of W phase calculated using density-functional perturbation theory (solid lines) and by EPW interpolation (dashed lines).}
    \label{phononbandW}
\end{figure}

Figures~\ref{phononband_Mg} and
\ref{phononbandW} compare the phonon dispersions
calculated directly using density-functional perturbation theory with
those obtained by EPW interpolation. The interpolated dispersions
closely reproduce the direct calculations for both hcp Mg and the
W phase, confirming the reliability of the interpolation used in the
electron--phonon calculations.

\section{3. Validation of Wannier interpolation}
For the electron thermal conductivity calculations, we used norm-conserving
pseudopotentials from PseudoDojo (v0.5) with the PBE exchange--correlation functional.
The lattice constants of the W phase and hcp Mg are obtained by structural
optimization, and the results are summarized in Table~\ref{tab:latt_dojo}.
\begin{table}[htbp]
\caption{Lattice constants calculated with PBE using PseudoDojo (v0.5) pseudopotentials, as used in the electron thermal conductivity calculations.}
\label{tab:latt_dojo}
\begin{tabular}{lccc}
\hline\hline
System & Functional & $a$ (\AA) & $c$ (\AA) \\
\hline
W phase & PBE  & 6.834 & --   \\
Mg      & PBE  & 3.213 & 5.143 \\
\hline\hline
\end{tabular}
\end{table}

\begin{figure}[htbp]
    \centering
\includegraphics[width=0.75\linewidth,keepaspectratio]{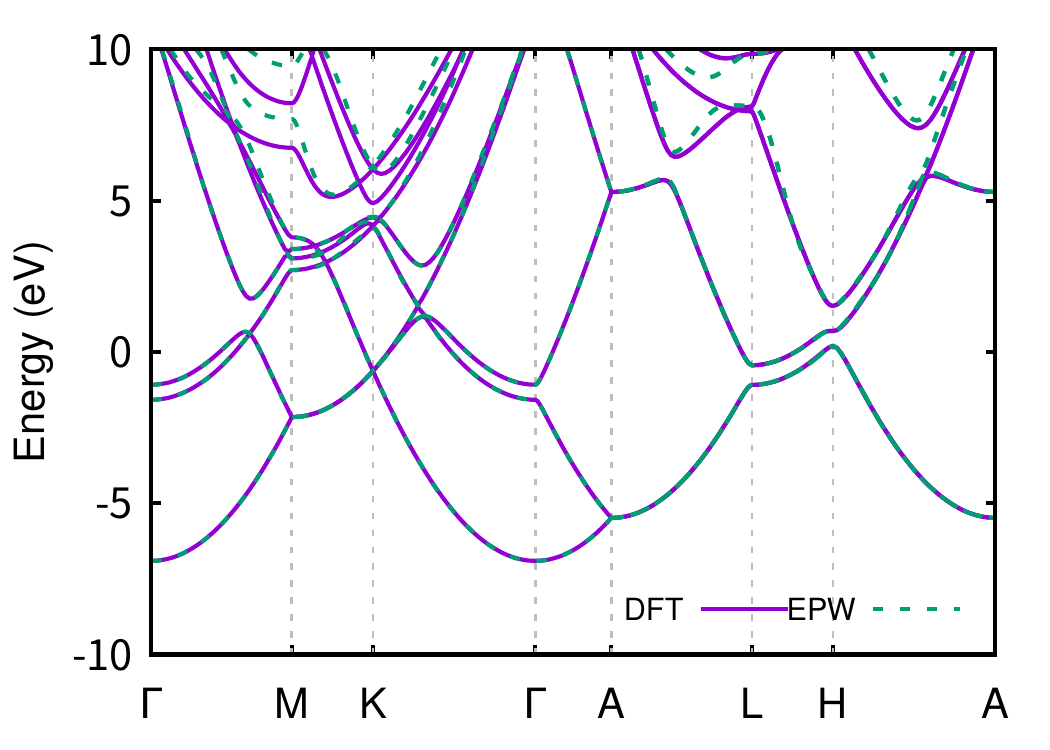}
    \caption{Electronic band structure of hcp Mg calculated using DFT (solid lines) and interpolated using maximally localized Wannier functions in EPW (dashed lines).}
    \label{bandMg}
\end{figure}

\begin{figure}[tb]
    \centering
    \includegraphics[
        width=0.75\linewidth,
        keepaspectratio
    ]{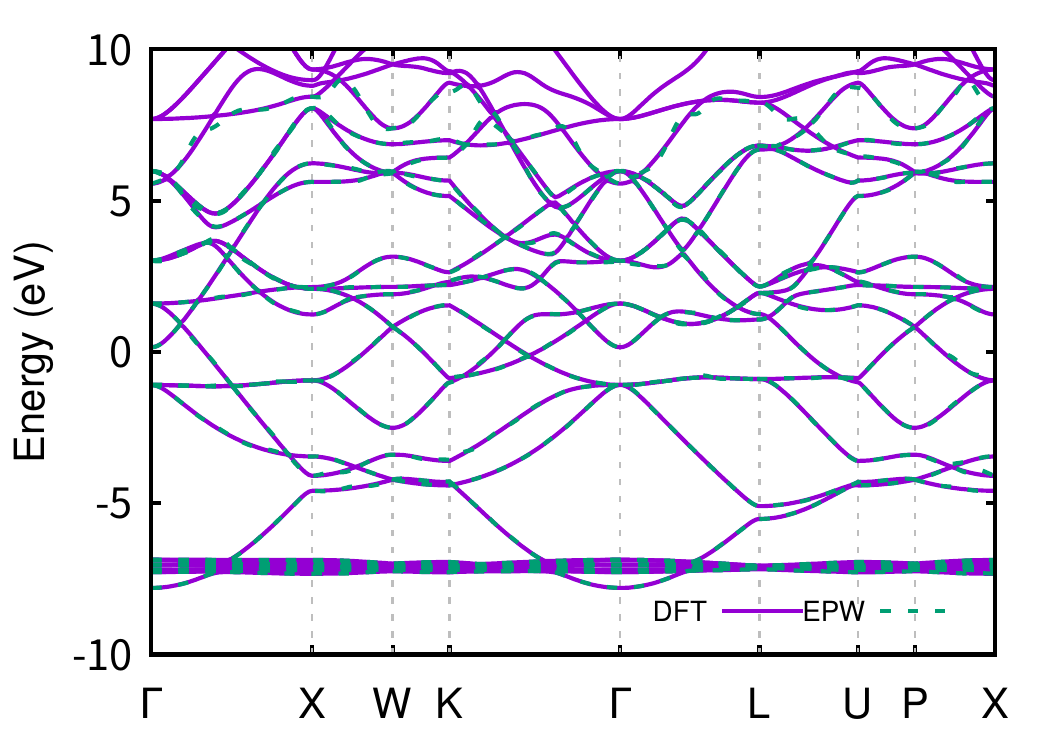}

    \caption{Electronic band structure of the ordered MgZn$_2$Y
    model of the W phase calculated directly from DFT (solid lines)
    and obtained by Wannier interpolation in EPW (dashed lines).
    The Fermi level is set to zero energy.}
    \label{fig:wannier_interpolation}
\end{figure}

Figures~\ref{bandMg} and~\ref{fig:wannier_interpolation} compare
the electronic bands calculated directly from DFT with those obtained
by Wannier interpolation for hcp Mg and the ordered MgZn$_2$Y model,
respectively. The interpolated bands closely reproduce the DFT bands
near the Fermi level.

\section{4. Directional dependence of the phonon group velocity}

\begin{figure}[htbp]
    \centering
    \includegraphics[width=0.7\linewidth, keepaspectratio]{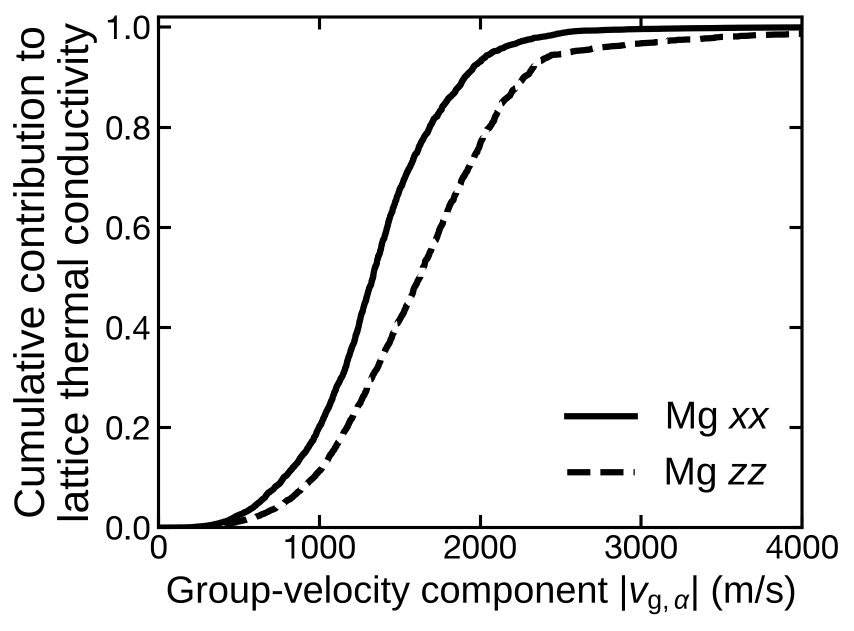}
    \caption{Normalized cumulative contribution to the lattice thermal
    conductivity of hcp Mg at 300~K as a function of the absolute
    phonon group-velocity components $|v_{\mathrm{g},x}|$ ($xx$, solid line)
    and $|v_{\mathrm{g},z}|$ ($zz$, dashed line).}
    \label{fig:si_groupvelocity_phonon}
\end{figure}

The lattice thermal conductivity of hcp Mg is anisotropic
($\kappa_{\mathrm{p}}^{xx}\neq\kappa_{\mathrm{p}}^{zz}$; Table~II of the main text),
whereas that of the cubic W phase is isotropic.
Figure~\ref{fig:si_groupvelocity_phonon} shows the normalized cumulative
contribution to the lattice thermal conductivity of hcp Mg as a function of
the absolute group-velocity component $|v_{\mathrm{g},\alpha}|$ for
$\alpha = x$ and $z$.
The $zz$ curve is shifted toward larger velocities than the $xx$ curve,
indicating that phonons with larger velocity components along the $c$ axis
contribute more strongly to $\kappa_{\mathrm{p}}^{zz}$, consistent with
$\kappa_{\mathrm{p}}^{zz}>\kappa_{\mathrm{p}}^{xx}$.
In the main text, the group-velocity dependence is discussed without
resolving the direction (Fig.~5), because this anisotropy has only a
small effect on the comparison between hcp Mg and the W phase.

\section{5. Phonon lifetimes}
\begin{figure}[tb]
    \centering
    \textbf{(a)}\par
    \includegraphics[width=0.78\linewidth]
    {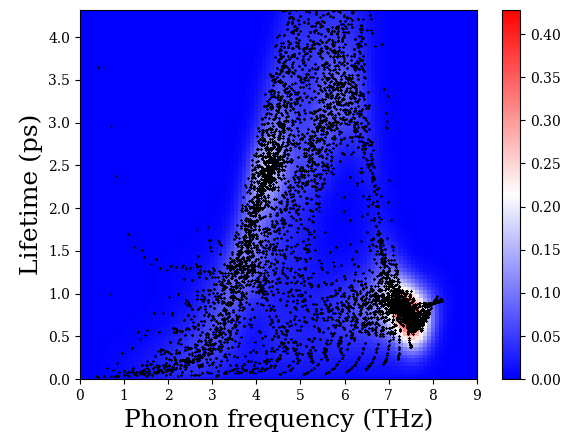}

    \par\vspace{0.7em}

    \textbf{(b)}\par
    \includegraphics[width=0.78\linewidth]
    {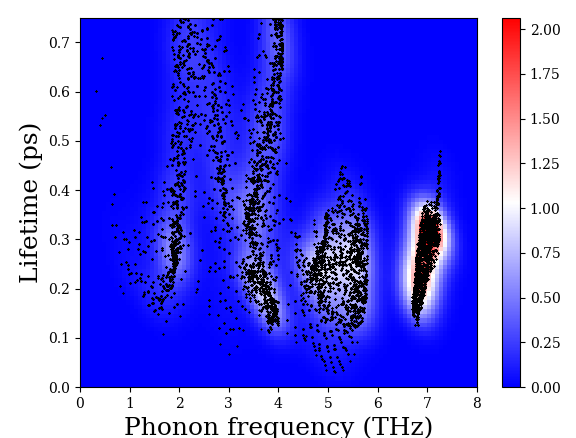}

    \caption{
    Phonon lifetimes at 300~K as a function of phonon
    frequency for (a) hcp Mg and (b) the W phase.
    The color scale represents the density of phonon modes
    in the frequency--lifetime plane, evaluated using
    Gaussian kernel density estimation (KDE).
    }
    \label{fig:si_lifetime_density}
\end{figure}

Figure~\ref{fig:si_lifetime_density} shows the phonon lifetimes and the
density of phonon modes as a function of phonon frequency at 300~K for
hcp Mg and the W phase.
The density was evaluated using Gaussian kernel density estimation (KDE).
Lighter regions in the background correspond to higher density of phonon modes.
Because the KDE is normalized, the maximum of the color scale reflects
how concentrated the phonon modes are in the frequency--lifetime plane.
The maximum for the W phase is higher than that for hcp Mg, indicating that the phonon modes of the W phase are concentrated in a narrower region of the plane.
Moreover, the high-density regions of the W phase are mostly located at
short lifetimes of 0.2--0.4~ps, indicating that the phonon lifetimes in
the W phase are short.
In contrast, the phonon lifetimes of hcp Mg extend up to more than 4~ps.



\section{6. Eliashberg spectral functions}
\begin{figure*}[tb]
    \centering
    \begin{minipage}[t]{0.48\textwidth}
        \centering
        \textbf{(a)}\par
        \includegraphics[
            width=\linewidth,
            keepaspectratio
        ]{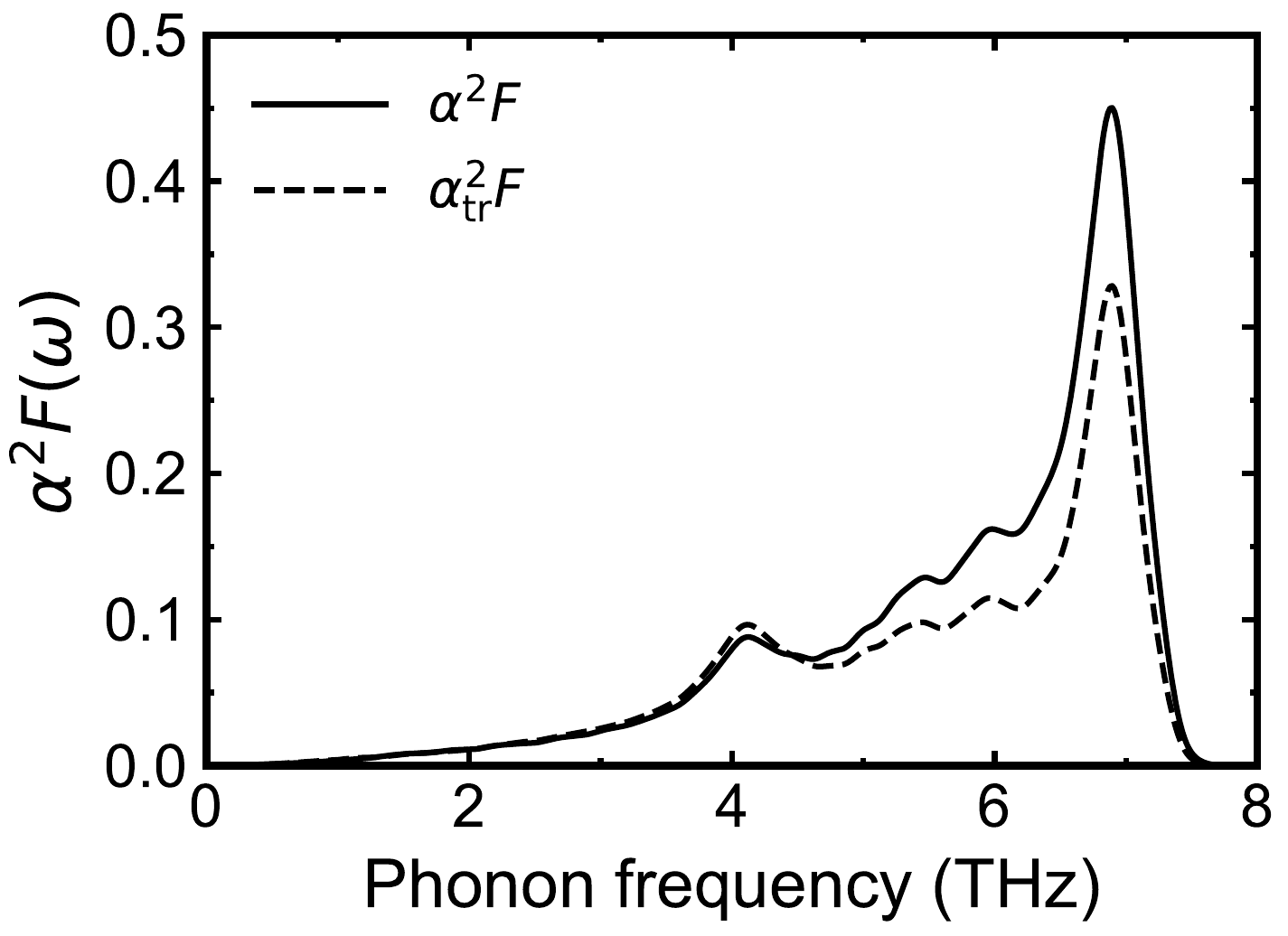}
    \end{minipage}
    \hfill
    \begin{minipage}[t]{0.48\textwidth}
        \centering
        \textbf{(b)}\par
        \includegraphics[
            width=\linewidth,
            keepaspectratio
        ]{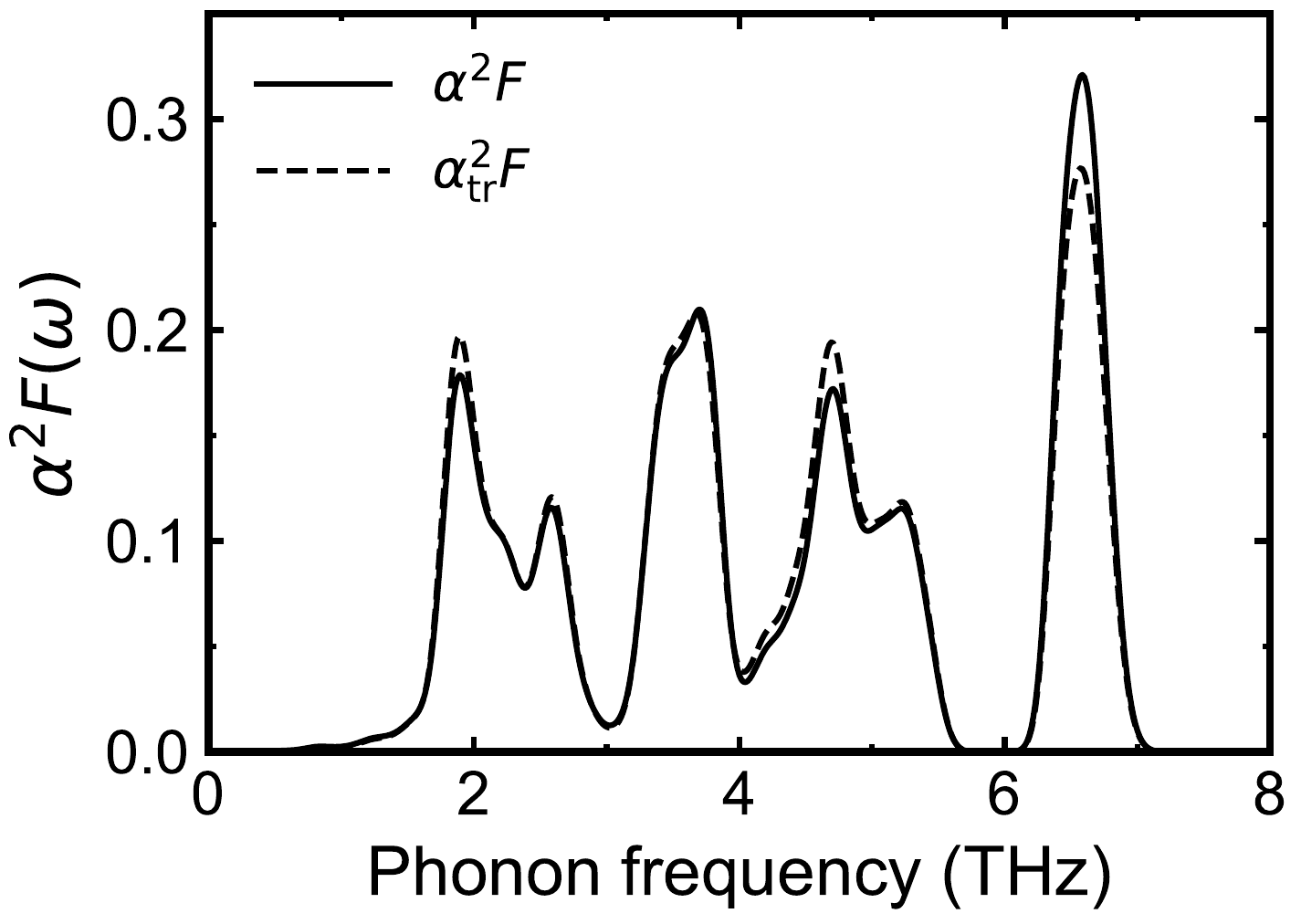}
    \end{minipage}

    \caption{Comparison of the Eliashberg spectral function,
    $\alpha^2F(\omega)$ (solid lines), and the transport Eliashberg
    spectral function, $\alpha_{\mathrm{tr}}^2F(\omega)$ (dashed
    lines), for (a) hcp Mg and (b) the W phase. The transport spectral
    function weights electron--phonon scattering processes according
    to their effectiveness in relaxing the electronic current.}

    \label{fig:a2f_comparison}
\end{figure*}

Figure~\ref{fig:a2f_comparison} compares the ordinary Eliashberg
spectral function, $\alpha^2F(\omega)$, with the transport
Eliashberg spectral function, $\alpha_{\mathrm{tr}}^2F(\omega)$.
The corresponding coupling parameters are defined as
\begin{align}
\lambda &=
2\int_0^\infty
\frac{\alpha^2F(\omega)}{\omega}\,d\omega, \\
\lambda_{\mathrm{tr}} &=
2\int_0^\infty
\frac{\alpha_{\mathrm{tr}}^2F(\omega)}{\omega}\,d\omega.
\end{align}
In $\alpha_{\mathrm{tr}}^2F(\omega)$, electron--phonon scattering
processes are additionally weighted according to their effectiveness
in relaxing the electronic current.

For hcp Mg, the transport spectral weight is lower than the ordinary
spectral weight, particularly in the high-frequency region. This
difference results in $\lambda_{\mathrm{tr}}=0.194$, compared with
$\lambda=0.234$, indicating that some electron--phonon scattering
processes contribute less effectively to current relaxation. In the
W phase, the two spectral functions have similar frequency
dependences and magnitudes, yielding
$\lambda_{\mathrm{tr}}=0.304$ and $\lambda=0.299$.
Thus, the electron--phonon scattering processes contributing to
$\lambda$ in the W phase receive broadly similar weights in the
transport spectral function.

These transport coupling parameters are presented for comparison and
are distinct from the weighted-average electron--phonon relaxation
times used in the constant-relaxation-time calculations of the
electronic thermal conductivity.

\section{7.~Brillouin-zone mesh convergence}

\subsection{Lattice thermal conductivity}
Table~\ref{tab:phononmesh} shows the dependence of the lattice thermal
conductivity at 300~K on the phonon $\mathbf q$ mesh used for transport.
The force constants were calculated using a $\mesh{5}{5}{3}$
primitive-cell supercell for hcp Mg and a $\mesh{2}{2}{2}$
conventional-cell supercell for the W phase. The electronic
$\mathbf k$ mesh for the supercell force calculations was
$\mesh{4}{4}{4}$ in both cases. Refining the mesh from the
penultimate to the final entry changes $\kappa_p$ by at most
$0.10~\kunit$ for hcp Mg and by $0.001~\kunit$ for the W phase.

\begin{table}[htbp]
\caption{Lattice thermal conductivity at 300~K as a function of the
phonon $\mathbf q$ mesh. The W phase is isotropic.}
\label{tab:phononmesh}
\begin{ruledtabular}
\begin{tabular}{lccc}
System & $\mathbf q$ mesh &
$\kappa_p^{xx}=\kappa_p^{yy}$ ($\kunit$) & $\kappa_p^{zz}$ ($\kunit$) \\
\hline
hcp Mg  & $\mesh{13}{13}{8}$  & 3.664 & 4.920 \\
        & $\mesh{15}{15}{9}$  & 3.601 & 4.734 \\
        & $\mesh{18}{18}{11}$ & 3.533 & 4.677 \\
        & $\mesh{31}{31}{19}$ & 3.435 & 4.627 \\
W phase & $\mesh{11}{11}{11}$ & 0.219 & 0.219 \\
        & $\mesh{13}{13}{13}$ & 0.222 & 0.222 \\
        & $\mesh{15}{15}{15}$ & 0.223 & 0.223 \\
\end{tabular}
\end{ruledtabular}
\end{table}

\subsection{Electron--phonon relaxation times}
Table~\ref{tab:epwmesh} shows the sensitivity of the energy-weighted
average relaxation time at 300~K to the fine EPW $\mathbf q$ mesh at
fixed electronic $\mathbf k$ mesh. Across the two meshes tested for
each phase, $\langle\tau_e\rangle$ differs by $0.06$~fs for hcp Mg
and $0.01$~fs for the W phase. The main-text calculations use the
$\mesh{40}{40}{28}$ mesh for hcp Mg and $\mesh{16}{16}{16}$ for the W phase.

\begin{table}[htbp]
\caption{Energy-weighted average electron--phonon relaxation times at
300~K calculated with different fine EPW $\mathbf q$ meshes.}
\label{tab:epwmesh}
\begin{ruledtabular}
\begin{tabular}{lccc}
System & Fine $\mathbf k$ mesh & Fine $\mathbf q$ mesh & $\langle\tau_e\rangle$ (fs) \\
\hline
hcp Mg  & $\mesh{60}{60}{40}$ & $\mesh{30}{30}{20}$ & 16.14 \\
        & $\mesh{60}{60}{40}$ & $\mesh{40}{40}{28}$ & 16.08 \\
W phase & $\mesh{60}{60}{60}$ & $\mesh{16}{16}{16}$ & 13.38 \\
        & $\mesh{60}{60}{60}$ & $\mesh{20}{20}{20}$ & 13.39 \\
\end{tabular}
\end{ruledtabular}
\end{table}

\subsection{Electronic thermal conductivity}
Table~\ref{tab:elecmesh} compares the 300~K BoltzWann results
obtained in the constant-relaxation-time approximation. For each
phase, the transport distribution includes the phase-specific
constant relaxation time used in the main text and Fig.~6
(16.08~fs for hcp Mg and 13.38~fs for the W phase).

\begin{table}[htbp]
\caption{Electronic thermal conductivity at 300~K as a function of
the BoltzWann $\mathbf k$ mesh.}
\label{tab:elecmesh}
\begin{ruledtabular}
\begin{tabular}{lccc}
System & $\mathbf k$ mesh &
$\kappa_e^{xx}=\kappa_e^{yy}$ ($\kunit$) & $\kappa_e^{zz}$ ($\kunit$) \\
\hline
hcp Mg  & $\mesh{60}{60}{40}$   & 130.7 & 153.2 \\
       & $\mesh{100}{100}{66}$ & 134.1 & 154.5 \\
W phase & $\mesh{50}{50}{50}$   & 57.8  & 57.8 \\
        & $\mesh{100}{100}{100}$& 57.8  & 57.8 \\
\end{tabular}
\end{ruledtabular}
\end{table}

\section*{Data Availability}
Selected input and output files and analysis scripts
are available on Zenodo~\cite{WphaseData}.

\bibliography{library2}